\documentclass[aps,prx,twocolumn,superscriptaddress,longbibliography,
amsmath,amssymb,floatfix,10pt]{revtex4-2}

\usepackage{comment}
\usepackage{placeins}
\usepackage{graphicx}
\usepackage{bm}
\usepackage{booktabs}
\usepackage{mathtools}
\usepackage{xcolor}
\makeatletter
\@ifl@t@r\fmtversion{2023-06-01}{%
  \let\label\DraftKernelLabel
  \let\ltx@label\label
}{}
\makeatother
\usepackage[colorlinks,linkcolor=blue,anchorcolor=blue,
citecolor=blue,urlcolor=blue]{hyperref}
\usepackage{physics}
\usepackage{inputenc}

\DeclareMathOperator{\Var}{Var}
\newcommand{\FQ}{F_Q}

\begin{document}

\title{Harnessing Thermalization for Quantum-Enhanced Sensing with Many-Body Scars}
\author{Xiaoshui Lin}
\affiliation{Department of Physics, Washington University, St. Louis, Missouri 63130, USA}

\author{Jiahao Yan}
\affiliation{Department of Physics, Washington University, St. Louis, Missouri 63130, USA}

\author{Chong Zu}
\affiliation{Department of Physics, Washington University, St. Louis, Missouri 63130, USA}
\affiliation{Center for Quantum Leaps, Washington University, St. Louis, Missouri 63130, USA}

\author{Chuanwei Zhang}
\email{chuanwei.zhang@wustl.edu}
\affiliation{Department of Physics, Washington University, St. Louis, Missouri 63130, USA}
\affiliation{Center for Quantum Leaps, Washington University, St. Louis, Missouri 63130, USA}

\begin{abstract}
Thermalization is generally considered detrimental to quantum-enhanced sensing, as it can wash out the metrological correlations.
However, how this thermalization can instead be harnessed to generate metrologically useful entanglement remains an open question.
Here, we introduce a universal sensing protocol based on the coherent dynamical contrast between scarred and thermalizing branches arising from thermalization.
In this protocol, a local unitary rotation prepares a balanced, separable superposition of two branches.
Then, the observables in the thermal branch inevitably thermalize, while the scarred branch remains stationary, amplifying the initially slight and local branch difference into a macroscopic contrast before signal encoding.
This dynamical contrast, together with preserved interbranch coherence, yields quadratic scaling of the quantum Fisher information with system size when the contrast is extensive (i.e., proportional to the number of sensors).
Finally, this metrological gain is accessible through a single-site measurement following interaction-based decoding.
We numerically demonstrate sensitivity beyond the standard quantum limit in a facilitated Rydberg array, with finite-size extrapolation suggesting a gain of $13.3$ dB over this limit for $N=100$ atoms.
These results establish thermalization-induced coherent dynamical contrast as a new metrological resource for the first time.
\end{abstract}
\maketitle

\section{Introduction}

Entanglement is a central resource for quantum-enhanced sensing, allowing suitably correlated probe states to surpass the standard quantum limit (SQL) that is set by independent sensors~\cite{Degen2017Quantum, Pezze2018Quantum, Giovannetti2011Advances, Giovannetti2006Quantum}.
Examples of metrologically useful probe states that have been widely studied include spin-squeezed states~\cite{Ma2011Quantum, Kitagawa1993Squeezed, Bornet2023Scalable, Eckner2023Realizing, Wu2025Spin, Leroux2010Implementation, Block2024Scalable, Comparin2022Scalable, Perlin2020Spin, Robinson2024Direct}, Greenberger-Horne-Zeilinger (GHZ) states~\cite{Bollinger1996Optimal, Zhang2024Fast}, and Dicke states~\cite{Holland1993Interferometric, Lucke2011Twin, Zou2018Beating}.
Preparation of these states requires controlled interactions between sensors to establish the necessary multipartite correlations.
However, generic interacting dynamics, including those arising from unwanted couplings and disorders, can drive thermalization in isolated many-body systems~\cite{Kaufman2016Quantum, DAlessio2016From}, impeding the buildup and preservation of metrologically useful correlations~\cite{Dooley2023Entanglement, Hyllus2010Not}.
In particular, away from criticality, when connected correlation functions remain short-ranged, the long-time QFI remains extensive, $F_Q=\mathcal {O} (N)$, where $N$ is the number of sensors. 
Consequently, any metrological enhancement over the SQL is limited to an \(N\)-independent constant factor and does not grow with system size.~\cite{Desaules2022Extensive}.

Strategies for preparing and preserving such metrologically useful probe states aim to suppress unwanted interactions or protect the relevant correlations from thermalization~\cite{Pezze2018Quantum, Dooley2023Entanglement}.
Recent studies of weak ergodicity breaking offer such protection in nonintegrable many-body systems~\cite{Serbyn2021Quantum, Turner2018Weak}, where atypical quantum many-body scar states (MBSSs) form a nonthermal subspace~\cite{Choi2019Emergent, Shiraishi2017Systematic, Moudgalya2020EtaPairing}.
Preparing probe states within this subspace can sustain signal interrogation~\cite{Dooley2021Robust}, while additional nonlinear interactions that preserve the scar subspace enable spin squeezing~\cite{Dooley2023Entanglement}.
Certain scar families also exhibit superextensive quantum Fisher information (QFI), indicating metrologically useful entanglement~\cite{Desaules2022Extensive, Hyllus2012Fisher}.
Nevertheless, preparing these highly entangled many-body scar states and converting their entanglement into measurable sensitivity gain remain challenging~\cite{Desaules2022Extensive, Dooley2023Entanglement}.

Thus, thermalization is typically viewed as detrimental to metrologically useful entanglement.
Suppressing thermalization allows controlled interactions to build the desired correlations during probe preparation.
Yet in an isolated many-body system initialized in a product state, thermalizing dynamics typically generate extensive bipartite entanglement even as local observables relax toward equilibrium.
Can we harness the very dynamics that generate extensive bipartite entanglement to create the multipartite entanglement needed for a sensing advantage that grows with system size?

Here, we present a protocol that harnesses the thermalization of one branch, coherently superposed with a stationary many-body scar branch, to generate metrologically useful entanglement [Fig.~\ref{fig1-schematic}].
Starting from a direct-product MBSS, a single-site rotation prepares a balanced, initially separable superposition of the scarred and thermalizing branches.
Then, under the same Hamiltonian, the thermalizing branch relaxes, and its observables approach thermal equilibrium, while the scarred branch remains unchanged.
This thermalizing process in the thermal branch amplifies the initially slight branch difference in the signal generator into a macroscopic coherent dynamical contrast at later times.
The square of this dynamical contrast directly contributes to the QFI, which is a Heisenberg-scaling-like sensing resource when it is extensive.
To access this metrological gain, we design a time-reversal decoding process that maps it to a single-site measurement.

We propose an implementation in a facilitated Rydberg atom array for sensing spatially uniform shifts of the ground–Rydberg transition frequency, in which the many-body scar state is robust against static onsite disorder.
Such shifts can arise from weak electric-field variations around a nonzero bias field through the differential Stark effect.
Numerical simulations demonstrate QFI above the separable-state bound and local-readout sensitivity beyond the SQL, with finite-size scaling consistent with the contrast-based prediction.
Our work harnesses thermalization to robustly generate metrological resources, paving a new way for quantum-enhanced sensing.

\section{Results}

\subsection{Quantum sensing and sensitivity bounds}

We consider $N$ particles sensing a weak external signal through $e^{-i\phi G}$, where $G=\sum_j g_j$ with $g_j$ the single-site operator (e.g., spin operator $s_j^z$).
There are three steps for a general quantum sensing task: (1) prepare an N-body probe state $\ket{\psi_0}$, (2) encode a small signal $\phi$ via $\exp(-i\phi G)$, (3) read out one observable $M$ on the rotated state $\ket{\psi_\phi}=\exp(-i\phi G)\ket{\psi_0}$.
We focus on estimating small signals near $\phi=0$, from which sensitivity at this operating point is quantified by error propagation,
\begin{equation}
(\Delta\phi) = \left.\frac{(\Delta M)_{\phi}} {|\partial_\phi\langle M\rangle_\phi|}\right|_{\phi=0},
\label{eq-qcrb}
\end{equation}
where $(\Delta M)_\phi$ is the standard deviation of $M$ in $\ket{\psi_\phi}$.
Our goal is to minimize this uncertainty through appropriate probe-state preparation and readout.
The QFI sets the fundamental bound on the achievable local sensitivity,
$(\Delta\phi)\ge 1/\sqrt{F_Q}$~\cite{Braunstein1994Statistical}.
For a pure probe state, the QFI is four times the variance of the signal generator, $F_Q=4\operatorname{Var}_{\psi_0}(G)$.
For bounded single-site generators, separable probe states have at most $\FQ=\mathcal O(N)$, giving SQL scaling $(\Delta\phi)\propto1/\sqrt N$.
Exceeding the separable-state QFI bound witnesses metrologically useful entanglement~\cite{Hyllus2012Fisher, Guhne2009Entanglement}, which we generate through dedicated inter-sensor interactions.

\begin{figure}[!t]
\centering
\includegraphics[width=0.99\linewidth]{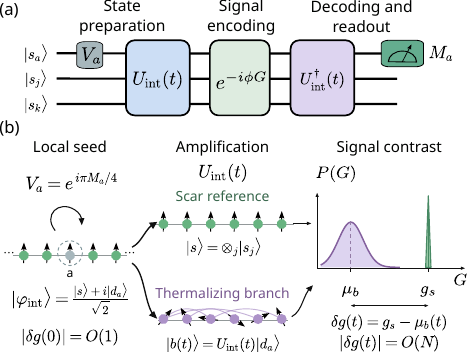}
\caption{\textbf{General sensing protocol based on coherent dynamical contrast.}
(a) A product reference $|s\rangle=\bigotimes_j|s_j\rangle$ satisfies $H|s\rangle=0$ and $G|s\rangle=g_s|s\rangle$.
A local unitary $V_a=e^{i\pi M_a/4}$ and interacting evolution $U_{\rm int}(t)=e^{-iHt}$ prepare the probe state, followed by signal encoding $e^{-i\phi G}$, matched decoding $U_{\rm int}^{\dagger}(t)$, and measurement of a single-site observable $M_a$, which is the same generator of the rotation $V_a$.
The unitary rotation $V_a=e^{i\pi M_a/4}$ prepares $(|s\rangle+i|d_a\rangle)/\sqrt2$, where $|d_a\rangle$ differs from $|s\rangle$ only at site $a$ and $M_a$ exchanges these orthogonal states.
(b) The same evolution preserves the scar reference (green) and spreads the local seed into an evolving component $|b(t)\rangle=U_{\rm int}(t)|d_a\rangle$ (purple), maintaining their coherent superposition.
Their initially local contrast can become extensive when their expectation values per particle differ.
The schematic generator distribution shows $g_s$ and $\mu_b(t)=\langle b(t)|G|b(t)\rangle$, separated by $|\delta g(t)|=|g_s-\mu_b(t)|$.
The matched local readout accesses this contrast contribution, giving single-shot sensitivity $\Delta\phi=1/|\delta g|$ near $\phi=0$.}
\label{fig1-schematic}
\end{figure}

\subsection{General protocol based on coherent dynamical contrast}
\label{sec-general-protocol}

Our protocol uses contrasting many-body dynamics to prepare an entangled probe state before the signal is applied, and then converts its metrological gain into a single-site response with interaction-based decoding and readout [Fig.~\ref{fig1-schematic}(a)].
We consider a many-body Hamiltonian $H$, which hosts exact MBSSs.
Hence, it can be written as a direct sum of the scarred and thermalizing sectors, respectively \cite{Serbyn2021Quantum, Moudgalya2024Exhaustive}
\begin{equation}
    H = H_{\rm scar}\oplus H_{\rm thermal}.
\end{equation}
We start the protocol with a direct-product scar state $\ket{s}=\bigotimes_j\ket{s_j}$ that is both an eigenstate of the preparation Hamiltonian $H$ and an eigenstate of the additive signal generator $G$
\begin{equation}
H\ket{s}=0,\qquad G \ket{s}= g_s\ket{s}.
\label{eq-reference-conditions}
\end{equation}
It can also be a superposition within a degenerate scar manifold.

To prepare a coherent superposition, we apply a local unitary $V_a=e^{-i\pi M_a/4}$ at site $a$, choosing the Hermitian generator $M_a$ with $M_a\ket{s} = \ket{d_a}$ and $M_a\ket{d_a} = \ket{s}$ such that $V_a\ket{s}=\ket{\varphi_{\rm int}}=(\ket{s}+i\ket{d_a})/\sqrt2$.
Here $\ket{d_a} = M_a \ket{s_a} \prod^{\otimes}_{j\neq a}\ket{s_j}$ is an orthogonal product state that differs from $\ket{s}$ only at site $a$.
The prepared state remains separable because the superposition involves only a single site. 
Correspondingly, the initial contrast in the additive generator $G$ is $\mathcal {O} (1)$.
Evolution under $U_{\rm int}(t)=e^{-iHt}$ then produces the probe state
\begin{equation}
\ket{\varphi(t)}=\frac{\ket{s}+i\ket{b(t)}}{\sqrt2},
\quad \ket{b(t)}=U_{\rm int}(t)\ket{d_a},
\label{eq-componentes}
\end{equation}
with $\langle s|b(t)\rangle=0$ at all times.
As illustrated in Fig.~\ref{fig1-schematic}(b), the same $U_{\rm int}(t)$ preserves the reference and spreads the local rotation created seed through the interaction, allowing observables within $\ket{b(t)}$ to relax while the full probe state remains coherent.

Now, we examine the metrologically useful entanglement within the state $\ket{\varphi(t)}$.
The condition in Eq.~\eqref{eq-reference-conditions} removes the cross matrix elements of both $G$ and $G^2$, giving the exact QFI decomposition (Supplemental information, SI, Sec.~S1, \cite{SI})
\begin{equation}
\FQ(t)=4 {\rm Var}_{\varphi_t}(G) =2\sigma_b^2(t)+[\delta g(t)]^2.
\label{eq-qfi}
\end{equation}
Here, $\sigma_b^2(t)=\Var_b(G)$ is the variance of $G$ in $\ket{b(t)}$, and $\delta g(t)=g_s-\mu_b(t)$ is the difference between the scar eigenvalue $g_s$ and the evolving thermal branch mean value $\mu_b(t)=\bra{b(t)}G\ket{b(t)}$.
The first term describes fluctuations within the thermal branch, whereas the second quantifies the QFI contribution from the dynamical contrast between the coherently superposed branches.

At short times, the effects from the initially local rotation are effectively confined to a finite region~\cite{Lieb1972The}, $|\delta g(t)|=O(1)$, so the contrast contribution in Eq.~\eqref{eq-qfi} is nonextensive.
At long times, the contrast reflects the distinct thermalization properties of the two branches: the scar remains a stationary and atypical eigenstate that violates the eigenstate thermalization hypothesis (ETH), whereas the evolving thermal branch is assumed to obey ETH~\cite{Serbyn2021Quantum, Srednicki1994Chaos, Rigol2008Thermalization, DAlessio2016From}.
For a narrow energy-density distribution, ETH relates the component's long-time-averaged generator expectation to the corresponding thermal value~\cite{DAlessio2016From},
\begin{equation}
\overline{\mu_b}\equiv\lim_{T\to\infty}\frac1T\int_0^T\mu_b(t)dt \simeq\langle G\rangle_{\rm th}.
\label{eq-eth-branch-average}
\end{equation}
Here, the thermal ensemble denotes the microcanonical ensemble at the initial state's energy density.
The scar state's generator expectation $g_s$ is generally different from this value.
If $g_s/N\to g_{\rm sc}$ and $\langle G\rangle_{\rm th}/N\to g_{\rm th}$ with $g_{\rm sc}\ne g_{\rm th}$, the long-time-averaged contrast is extensive,
\begin{equation}
\overline{\delta g}=\lim_{T\to\infty} \frac1T\int_0^T\delta g(t) dt = g_s-\overline{\mu_b} \simeq N (g_{\rm sc}-g_{\rm th}).
\label{eq-eth-extensive-contrast}
\end{equation}
Under this condition, relaxation toward the thermal expectation value can amplify the initial local difference into a macroscopic contrast while the full probe state remains coherent.
This amplification requires $G$ not to be conserved by $H$.
When equilibration yields an extensive contrast, and the evolving component has short-range connected correlations among the local terms in $G$, Eq.~\eqref{eq-qfi} separates an $O(N)$ variance contribution from an $O(N^2)$ contrast contribution.
Thermalization can thereby make the coherent contrast the dominant term of metrological gain in Eq.~\eqref{eq-qfi}.

While QFI sets the ultimate sensitivity lower bound, accessing large QFI requires an appropriate measurement, whose finite resolution and noise can limit the attainable sensitivity~\cite{Frowis2016Detecting, Kurdzialek2023Measurement}.
For the local readout in Fig.~\ref{fig1-schematic}(a), we choose $M_a$ satisfying $M_a\ket{s}=\ket{d_a}$ and $M_a\ket{d_a}=\ket{s}$, so that $V_a=e^{i\pi M_a/4}$.
After encoding with $e^{-i\phi G}$, we apply the matched time-reverse decoder $U_{\rm Read}=U_{\rm int}^{\dagger}$~\cite{Colombo2022TimeReversalBased, Davis2016Approaching, Macri2016Loschmidt, Nolan2017Optimal}, while other type of interaction-based decoder is also possible.
In this setting, the final state before measurement is
\begin{equation}
\ket{\varphi_f(\phi,t)}=U_{\rm int}^{\dagger}e^{-i\phi G}U_{\rm int}\ket{\varphi_{\rm int}}.
\label{eq-echo}
\end{equation}
We then measure $M_a$ at the rotated site $a$.
At zero signal, the matched echo restores the initial product state and its local noise, with $\langle M_a\rangle_{\rm int}=0$ and $(\Delta M_a)_{\rm int}^2=1$.
Defining $\widetilde G=U_{\rm int}^\dagger G U_{\rm int}$, the exchange action of $M_a$ gives the transduction rate (SI, Sec.~S1.2, \cite{SI})
\begin{equation}
\left.\partial_\phi\langle M_a\rangle_{\phi,t}\right|_{\phi=0}
=i\langle[\widetilde G,M_a]\rangle_{\varphi_{\rm int}}
=-\delta g(t).
\label{eq-general-local-slope}
\end{equation}
For nonzero contrast, the single-shot error-propagation sensitivity is
\begin{equation}
(\Delta\phi)^2= \frac{(\Delta M_a)^2_{\rm int}}{|\left.\partial_\phi\langle M_a\rangle_{\phi,t}\right|_{\phi=0}|^2}= \frac{1}{[\delta g(t)]^2}.
\label{eq-readout}
\end{equation}
This readout accurately captures the contrast contribution. 
It approaches the QFI limit when $\sigma_b^2\leq [(\delta g)^2]$, as for $|\delta g|\propto N$ and $\sigma_b^2=\mathcal O(N)$ with $N \gg 1$.

\subsection{Many-body scar states and dynamical contrast in a facilitated Rydberg array}
\label{sec-rydberg}

\begin{figure*}[!t]
\centering
\includegraphics[width=0.8\textwidth]{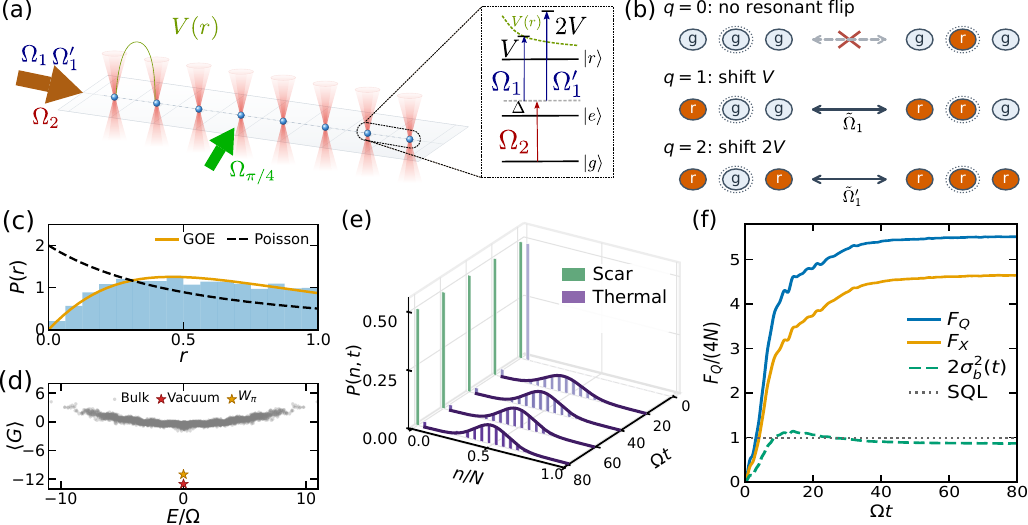}
\caption{
\textbf{Facilitation and dynamical contrast in a Rydberg chain.}
(a) The atoms are trapped in a one-dimensional optical-tweezer array with lasers coupling their internal states. 
The green arrow marks the local preparation pulse.
(b) Rydberg interaction shifts compensate the laser detunings, enabling resonant flips of the circled atom conditioned on the excitation of its neighbors. The two drive components address shifts of V and $2V$ for one- and two-excited neighbors, respectively.
(c) Distribution of adjacent-level gap ratios, calculated separately within the Hamiltonian blocks with even and odd spatial-reflection parity and then pooled. Solid gold and dashed black curves show the GOE and Poisson predictions, respectively.
(d) Eigenstate expectation values of $G=\sum_j Z_j$ versus eigenenergy of $H_{\rm eff}$.
The vacuum $\ket{s}$ and $\ket{W_\pi}$ scar states, defined in Eq.~\eqref{eq-rydberg-scar-states}, are marked by red and gold stars, respectively.
Gray points show all remaining eigenstates.
(e) Discrete excitation-number probabilities at $\Omega t=0,20,40,60,80$, plotted against $n/N$.
Green and purple bars denote the vacuum and seeded contributions, respectively.
The purple curve is a guide to the eye.
(f) The dynamics for QFI, $F_Q$, squared contrast, $F_X=[\delta g(t)]^2$, and thermal branch variance $\sigma_b^2(t)$.
Here, the SQL is given by $F_Q/(4N)=1$.
Panels (c,d) use $N=13$, and panels (e,f) use $N=21$, with open boundaries and $\tilde\Omega=\tilde\Omega'=\Omega$.}
\label{fig-rydberg-mechanism}
\end{figure*}

We consider an implementation in a one-dimensional array of $N$ atoms held in optical tweezers~\cite{Bernien2017Probing} [Fig.~\ref{fig-rydberg-mechanism}(a)].
Each atom has a ground state $\ket g$ and a Rydberg state $\ket r$, with $n_j=\ket r_j\bra r$.
We retain the nearest-neighbor van der Waals repulsive interaction $Vn_jn_{j+1}$, with $V>0$~\cite{Sibalic2017ARC}.
Two effective drive components with amplitudes $\tilde\Omega = \Omega_1\Omega_2/\Delta$ and $\tilde\Omega' = \Omega_1'\Omega_2/\Delta$ are detuned by $V$ and $2V$, respectively.
With the nearest-neighbor Rydberg atom interaction, an atom with $q=0,1,2$ excited neighbors has a transition shift $qV$.
The two drive components therefore resonantly address $q=1$ and $q=2$, while an atom with no excited neighbor remains off resonance [Fig.~\ref{fig-rydberg-mechanism}(b)].
For $V\gg|\tilde\Omega|,|\tilde\Omega'|$, the effective dynamics are governed by the facilitated Hamiltonian~\cite{Ostmann2019Localization, Wintermantel2020Unitary} (see Methods, Sec.~\ref{sec-methods-rydberg-model})
\begin{equation}
H_{\rm eff}=\sum_j[\tilde\Omega P_j+\tilde\Omega'P_j']X_j,
\label{eq-rydberg-effective}
\end{equation}
where $\sigma_j^+=\ket r_j\bra g$, $X_j=\sigma_j^++\sigma_j^-$, $P_j=n_{j-1}(1-n_{j+1})+(1-n_{j-1})n_{j+1}$ project onto an excited neighbor and $P_j'=n_{j-1}n_{j+1}$ project onto two excited neighbors.
We choose equal real amplitudes $\tilde\Omega=\tilde\Omega'=\Omega$ without losing generality.
The two-neighbor term allows excitation clusters to merge and split, lifting the cluster-number conservation of the single-tone facilitation model~\cite{Ostmann2019Localization}.
This model exhibits reflection and chiral symmetry, which may have additional zero-energy degeneracy~\cite{Schecter2018Many-body}.
However, these zero-energy states are not many-body scar states and can be broken by adding a slight external energy-shift term $H_{\rm dis} = \sum_j h_j n_j$.
They are also absent in an odd-number Rydberg chain.
Please see the symmetry analysis given in Methods, Sec.~\ref{sec-methods-rydberg-scars}.

\subsubsection{Many-body scar states in a thermalizing background}

The model in Eq.~\eqref{eq-rydberg-effective} supports two explicit zero-energy scar states, the vacuum and a staggered single-excitation state, respectively,
\begin{equation}
\ket{s}=\ket g^{\otimes N},\qquad
\ket{W_\pi}=\frac{1}{\sqrt N}\sum_{j=1}^N(-1)^j X_j \ket s,
\label{eq-rydberg-scar-states}
\end{equation}
The vacuum is stationary because no conditional flip is allowed, while $\ket{W_\pi}$ is protected by destructive interference between neighboring single-excitation components. Their eigenstate properties are verified in Methods, Sec.~\ref{sec-methods-rydberg-scars}.

The other states form a thermalizing background in Eq.~\eqref{eq-rydberg-effective}, whose spectral statistics are consistent with those of a quantum chaotic system.
As shown in Fig.~\ref{fig-rydberg-mechanism}(c), its level-spacing gap-ratio distribution follows the Gaussian orthogonal ensemble (GOE) prediction, with $\langle r\rangle\simeq0.534$~\cite{Atas2013Distribution}, indicating the thermal background.
We further consider a collective operator $G=\sum_j Z_j = 2 N_r -N$, where $Z_j=2n_j-1$ and $N_r=\sum_jn_j$.
It is expected that $\bra{s}G\ket{s} = -N$ and $\bra{W_{\pi}}G\ket{W_{\pi}} = 2-N$, while the other state's expectation is a smooth function of eigen-energy $E$.
This is demonstrated in Fig.~\ref{fig-rydberg-mechanism}(d), where the expectation values of these two scar states are well separated from those of the bulk thermal eigenstates at comparable energies.
This separation provides the basis for the dynamical contrast and the associated metrological gain below.

\begin{figure*}[htbp!]
\centering
\includegraphics[width=0.8\linewidth]{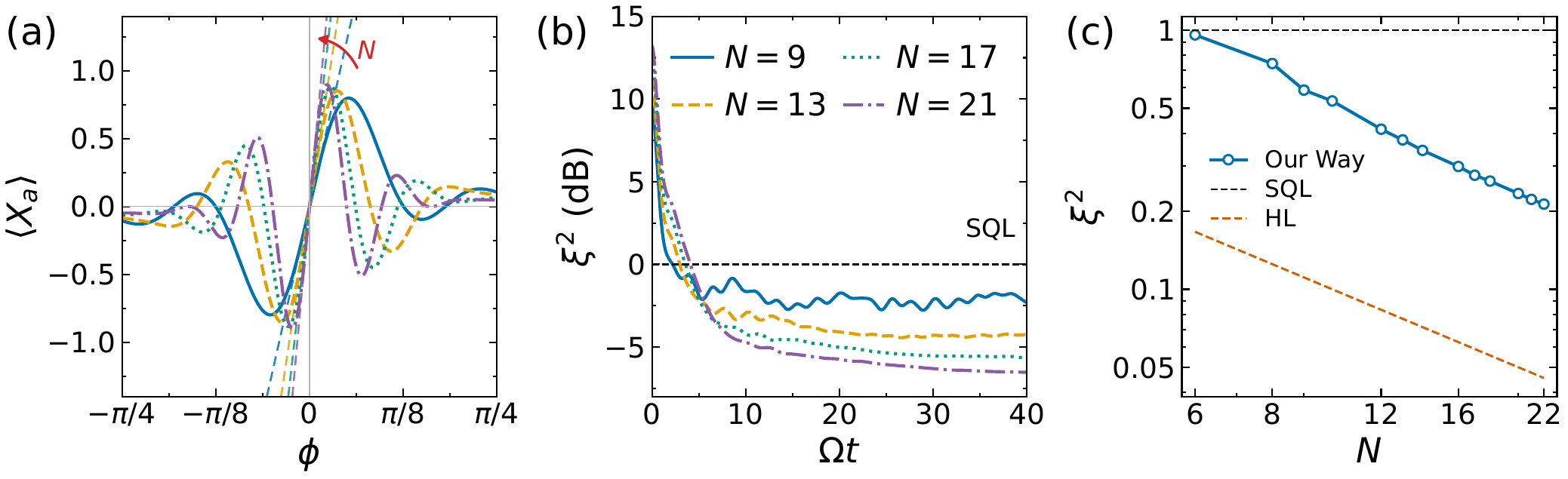}
\caption{\textbf{Local readout and sensitivity in the Rydberg implementation.}
(a) Full-state echo response $\langle X_a\rangle$ to phase encoding $e^{-i\phi G}$ over $-\pi/4\leq\phi\leq\pi/4$ for $N=9,13,17,21$, at the common preparation time $\Omega t=40$.
Both drive amplitudes are reversed in the effective model during the matched readout.
The straight dashed lines are tangents at $\phi=0$, with slopes $\partial_\phi\langle X_a\rangle|_0=2\langle N_r\rangle_b$. The red arrow indicates increasing system size and slope. Panels (a,b) use the same colors and system sizes; their shared legend is in (b).
(b) Single-shot sensitivity $\xi^2=(\delta\phi/\delta\phi_{\mathrm{SQL}})^2$, shown as $10\log_{10}\xi^2$ in decibels, for $N=9,13,17,21$.
For $G=\sum_j Z_j$, the local readout gives $\delta\phi=1/[2\langle N_r\rangle_b]$ at $\phi=0$, $\delta\phi_{\mathrm{SQL}}=1/(2\sqrt N)$ and $\xi^2=N/\langle N_r\rangle_b^2$.
(c) Sensitivity at the common time $\Omega t=40$ for $N=6,8,\ldots,22$ together with $N=9,13,17,21$, on logarithmic axes. Open blue circles show the protocol; black and vermilion dashed lines show the SQL, $\xi^2=1$, and the Heisenberg limit (HL), $\xi^2=1/N$, respectively.
These are finite-size, fixed-preparation-time results and do not include preparation and readout time in the resource budget.
Both effective conditional-flip amplitudes equal $\Omega$, with open boundaries; decay, dephasing, longer-range interactions and finite signal-encoding duration are not included.}
\label{fig-rydberg-readout}
\end{figure*}

\subsubsection{Dynamical contrast and quantum Fisher information from a single-site rotation}

With a set of exact MBSSs, we discuss how we can create a macroscopic dynamical contrast and metrological gain.
We start from the vacuum scar state $\ket{s}$ and apply a resonant single-site pulse at a central site $a$ before switching on the facilitation drives.
The pulse implements $V_a=e^{i\pi X_a/4}$, preparing the separable state $(\ket{s}+i\ket{d_a})/\sqrt2$ with $\ket{d_a}=X_a\ket{s}$.
Here, the vacuum state $\ket{s}$ serves as the non-thermal branch, while the state $\ket{d_a}$ represents the thermalizing branch.
They differ only at site $a$.
Subsequent evolution under $H_{\rm eff}$ produces the probe state in Eq.~\eqref{eq-componentes}, with $\ket{b(t)}=e^{-iH_{\rm eff}t}X_a\ket{s}$.
While the scar branch does not change, the thermal branch $\ket{b(t)}$ spreads and relaxes toward a finite excitation density $\langle N_r\rangle_{b(t)}$ in the thermalizing branch.
Both branches remain coherently superposed.

To resolve the dynamical contrast between the two branches, we examine the excitation-number distribution $P(n,t)$ shown in Fig.~\ref{fig-rydberg-mechanism}(e).
Here, $P(n,t)$ is the probability of finding $n$ Rydberg excitations in the probe state, with $n=0,\ldots,N$ corresponding to the generator eigenvalue $2n-N$. Its Fourier representation is given in Methods, Sec.~\ref{sec-methods-distributions}.
For this balanced superposition, $P(n,t)=[\delta_{n,0}+P_b(n,t)]/2$, where $P_b(n,t)$ is the excitation-number distribution in $\ket{b(t)}$.
Initially, the two peaks differ by only one excitation.
The vacuum peak remains fixed at $n=0$, while the single-excitation component distribution broadens and shifts toward a finite fraction of excited atoms.
The small residual peak at $n=1$, immediately beside the vacuum peak, contains the MBSS weight $W_\pi$ at finite size.
This contribution vanish as $N\to\infty$, since $|\langle W_\pi|d_a\rangle|^2=1/N$.
Below, we neglect the contribution from this MBSS.

This separation directly quantifies the dynamical contrast.
Since $g_s=-N$ and $\mu_b(t)=2\langle N_r\rangle_{b(t)}-N$, Eq.~\eqref{eq-qfi} becomes
\begin{align}
\delta g(t)&=-2\langle N_r\rangle_{b(t)}, \quad F_X(t)=[\delta g(t)]^2 = 4\langle N_r\rangle_{b(t)}^2, \nonumber \\
F_Q(t)&= F_X(t)+8\operatorname{Var}_{b(t)}(N_r).
\label{eq-rydberg-contrast-qfi}
\end{align}
The initially local contrast, $|\delta g(0)|=2$, becomes extensive when the seeded thermalizing branch reaches a finite excitation density $\langle N_r\rangle/N \propto \rm const$.
Fig~\ref{fig-rydberg-mechanism}(f) verifies this decomposition using the full discrete distributions, where we have $F_X=[\delta g(t)]^2$ grows to dominate the QFI, while $2\sigma_b^2=8\operatorname{Var}_b(N_r)$ is a smaller contribution from fluctuations within the thermal branch.
The static detuning disorder $H_{\rm dis} = \sum_j h_j n_j$ preserves the vacuum scar since $H_{\rm dis}\ket{s}=0$, thereby supporting robust gain generation, while the seeded branch develops an extensive excitation contrast.
These metrological gains can be retained when the accumulated effects of experimental imperfections remain sufficiently weak (see SI Sec.~S2.1~\cite{SI}, including Ref.~\cite{Eckardt2015HighFrequency}).

\subsubsection{Interaction-based readout and metrological gain scaling}
\label{sec-rydberg-readout}

After preparing the probe state for a time $t$, we switch off the facilitation drives and encode the signal phase through $e^{-i\phi G}$, with $G=2N_r-N$.
We then apply the inverse preparation evolution $U_{\rm int}^{\dagger}(t)$ for the same duration and measure $X_a$ at the initially rotated site, following Eq.~\eqref{eq-echo}.
A local analysis rotation about $y$ converts this measurement into site-resolved population detection, as detailed in Methods, Sec.~\ref{sec-methods-rydberg-readout}.

Physically, this signal corresponds to a spatially uniform energy shift $\delta\omega$ of the ground-Rydberg transition angular frequency.
Its contribution $H_{\rm sig}=\delta\omega N_r=(\delta\omega/2)G+\mathrm{const}$ gives $\phi=\delta\omega\tau/2$ for an encoding time $\tau$.
This shift can be induced by the electric field on the Rydberg state or by magnetic-field-induced Zeeman shifts that differ between $\ket{g}$ and $\ket{r}$~\cite{Nipper2012Highly, Schlossberger2025TwoDimensional, Dietsche2019HighSensitivity, Ding2022Enhanced, Sedlacek2012Microwave, Facon2016Sensitive, Xue2019Rydberg}.
The time-reverse process is enabled by a common $\pi$ optical phase shift for $\Omega_2$.
The optical control sequence and timing conditions are detailed in Methods, Sec.~\ref{sec-methods-rydberg-readout}.

Fig.~\ref{fig-rydberg-readout}(a) presents that the measurement response $\langle X_a\rangle_{\phi,t}$ becomes steeper near $\phi=0$ as the system size increases.
The dashed tangents have slopes $\left.\partial_\phi\langle X_a\rangle\right|_0=|\delta g(t)|$, directly reflecting the dynamical-contrast-induced metrological gain during preparation.
At zero signal, the echo restores the initial product state, for which $\langle X_a\rangle=0$ and $(\Delta X_a)^2=1$.
Using $\delta\phi_{\rm SQL}=1/(2\sqrt N)$, the relative sensitivity over SQL is given by
\begin{equation}
\xi^2=\frac{(\delta\phi)^2}{(\delta\phi_{\rm SQL})^2}
=\frac{4N}{F_X}=\frac{N}{\langle N_r\rangle_b^2}.
\label{eq-rydberg-sensitivity}
\end{equation}
Fig.~\ref{fig-rydberg-readout}(b) shows $\xi^2$ falling below the SQL as the thermalizing branch spreads and the contrast develops.
Fig.~\ref{fig-rydberg-readout}(c) shows the size dependence at the common preparation time $\Omega t=40$.
For the largest simulated chain, $N=22$, the local readout reaches $\xi^2\simeq0.213$, corresponding to $10\log_{10}\xi^2\simeq-6.71$ dB.
The fitting gives $\xi^2 \simeq 4.7/N$.
Extrapolating this scaling to $N=100$ gives $\xi^2\simeq0.047$, or approximately $-13.3$ dB.
These results show how the contrast generated by the distinct scarred and thermalizing dynamics translates into an accessible metrological gain via a single-site readout.
This metrological advantage is also accessible from site-resolved readout (see SI Sec.~S2.2~\cite{SI}, including Ref.~\cite{Wilk2010Entanglement}).

\FloatBarrier

\section{Discussion}

In summary, we have presented a protocol that harnesses thermalization during state preparation to generate metrologically useful entanglement from an initially separable probe state.
During preparation, the expectation value of the signal generator in the locally seeded branch relaxes toward its thermal value, while the scarred branch remains stationary.
The resulting coherent dynamical contrast grows from an initially small difference to a macroscopic one within the probe state.
This dynamical contrast indicates a non-trivial contribution to the metrological sensitivity, which can be read out via an interaction-based single-site measurement.
The facilitated Rydberg array senses uniform energy shifts induced by electric or magnetic fields, with vacuum-scar state protection that supports robust metrological gain generation under static detuning disorder.

The formulation in terms of coherent dynamical contrast provides a basis for extending the protocol to other interacting systems.
Examples include a \mbox{spin-1} Dzyaloshinskii-Moriya realization (SI, Sec.~S3~\cite{SI}), metrological resource generation in an engineered NV-center model~\cite{Zhou2024Robust} (SI, Sec.~S4.1~\cite{SI}), and a digital implementation using controlled-Z gates and local rotations (SI, Sec.~S4.2~\cite{SI}).
The sensitivity of scar dynamics to disorder~\cite{MondragonShem2021Fate} is also addressed for the spin-1 realization in SI Sec.~S3~\cite{SI}.
Related work on spin-1 XY interactions and many-body scars further motivates extensions to suitably engineered trapped-ion systems~\cite{Senko2015Realization,Schecter2019Weak}.

There are several immediate motivated directions: (1). An important direction is to extend the protocol to open quantum systems.
Scar states embedded in decoherence-free subspaces~\cite{Wang2024Embedding} and coherent open-quantum-system dynamics~\cite{Young2025Engineering} are possible ingredients for this extension.
The competition between information spreading and noise~\cite{Schuster2023Operator} calls for balancing contrast growth with coherence retention, while assessing robustness through the retained QFI and its accessibility to measurement~\cite{Lu2015Robust}.
(2).~Another direction is to combine signal encoding with contrast generation processes, allowing the signal response to accumulate as the branches' difference builds up.
(3).~More broadly, distinct dynamics beyond exact scar systems may also generate useful contrast between coherently superposed states.
Branches with different relaxation times, dynamical constraints, or revival dynamics are potential candidates.
Both branches could evolve, raising the question of when their generator expectation values begin to differ macroscopically.

Our protocol demonstrates, for the first time, how thermalization can be harnessed to generate metrologically useful entanglement through coherent dynamical contrast.
We further provide an explicit interaction-based readout that converts this contrast into enhanced sensitivity using single-site measurements.
The proposed implementation in a facilitated Rydberg atom array connects resource generation and readout to experimentally available controls, providing a concrete route toward practical quantum-enhanced sensors.


\section{Methods}
\label{sec-methods}

\subsection{Effective Hamiltonian in Facilitated Rydberg Atom Array}
\label{sec-methods-rydberg-model}

The optical field $\Omega_2$ couples $\ket g$ to an intermediate excited state $\ket e$, while $\Omega_1$ and $\Omega_1'$ provide two frequency components on the $\ket e\leftrightarrow\ket r$ transition.
For a common intermediate-state detuning $|\Delta|\gg|\Omega_1|,|\Omega_1'|,|\Omega_2|,V$, eliminating $\ket e$ and compensating the light shifts gives two effective couplings $\tilde\Omega=\Omega_1\Omega_2/\Delta$ and $\tilde\Omega'=\Omega_1'\Omega_2/\Delta$, with two-photon detuning of $V$ and $2V$, respectively.
We therefore have a driven Rydberg Hamiltonian of
\begin{align}
H_{\rm R}(t)&=V\sum_{j=1}^{N-1}n_jn_{j+1} +\sum_{j=1}^{N}\left[f(t)\sigma_j^++\mathrm{H.c.}\right],
\label{eq-rydberg-native}
\end{align}
in the rotating frame, where $f(t)=\tilde\Omega e^{-iVt}+\tilde\Omega'e^{-2iVt}$ and $\sigma_j^+=\ket r_j\bra g$.
In the interaction picture of $H_V=V\sum_jn_jn_{j+1}$, the raising operator acquires the phase $e^{iV(n_{j-1}+n_{j+1})t}$.
For $V\gg|\tilde\Omega|,|\tilde\Omega'|$, neglecting the rapidly oscillating terms gives the effective Hamiltonian in Eq.~\eqref{eq-rydberg-effective}.

\subsection{Symmetries, Zero Modes, and Exact Scar States}
\label{sec-methods-rydberg-scars}

For an even number of sites, the uniform open chain supports a degenerate zero-energy manifold protected by the combination of spatial reflection and chiral symmetries~\cite{Schecter2018Many-body}.
These symmetries act on the effective Hamiltonian as
\begin{equation}
    RH_{\rm eff}R = H_{\rm eff}, \quad  CH_{\rm eff}C = -H_{\rm eff},
\label{eq-rydberg-symmetries}
\end{equation}
where $R$ reverses the order of sites and $C=(-1)^{N_r}$ is the chiral operator, with $N_r=\sum_jn_j$.
This degeneracy is fragile to perturbations that break the protecting symmetries.
For instance, a uniform detuning $hN_r$ breaks the chiral symmetry, lifts the degeneracy, and allows generic zero modes to hybridize with the thermal bulk.
For odd $N$, the two chiral sectors within each reflection block have equal dimensions, so these symmetries no longer enforce the additional zero-energy degeneracy.
However, this model still supports two explicit MBSSs for both even and odd chains, which remain exact eigenstates under the detuning perturbation.

The two states in Eq.~\eqref{eq-rydberg-scar-states} can be verified directly.
For vacuum state $\ket{s}$, we can find $P_j\ket{s} = P_{j}^{\prime}\ket{s} = 0$ for all $j$, yeilding $H_{\rm eff}\ket{s} = 0$.
For $\ket{W_\pi}$, each single-excitation component $\ket j$ satisfies $P_k' X_j\ket s=0$ for all $k$ and $j$.
The only allowed flips around site $j$ for state $X_j\ket{s}$ are at sites $j-1$ or $j+1$. 
Thus, we have 
\begin{equation}
  H_{\rm eff} X_j \ket s=\Omega(X_{j-1}X_j+X_j X_{j+1})\ket{s}.  
\label{eq-rydberg-single-excitation-action}
\end{equation}
Terms involving sites outside the open chain are omitted.
Collecting these two contributions to each adjacent pair gives
\begin{align}
H_{\rm eff}\ket{W_\pi}
&\propto \sum_{j}[(-1)^j+(-1)^{j+1}]X_j X_{j+1}\ket{s} =0.
\label{eq-rydberg-wpi-cancellation}
\end{align}
Hence, $\ket{W_\pi}$ is an exact zero-energy eigenstate, protected by destructive interference between neighboring single-excitation components.

\subsection{Time Reversal and Local Readout}
\label{sec-methods-rydberg-readout}

In the readout process, the time reversal operator can be implemented by controlling the optical phases.
Both conditional-flip terms in Eq.~\eqref{eq-rydberg-effective} are linear in their effective drive amplitudes, so shifting both drive phases by $\pi$ gives
\begin{equation*}
(\tilde\Omega,\tilde\Omega')\longrightarrow(-\tilde\Omega,-\tilde\Omega'),
\qquad H_{\rm eff}\longrightarrow-H_{\rm eff}.
\end{equation*}
In the optical configuration of Fig.~\ref{fig-rydberg-mechanism}(a), the two effective couplings share the field $\Omega_2$, with $\tilde\Omega=\Omega_1\Omega_2/\Delta$ and $\tilde\Omega'=\Omega_1'\Omega_2/\Delta$.
A $\pi$ phase shift of this common field therefore reverses both amplitudes simultaneously.
Evolving for another time $t$ then implements
\begin{equation}
U_{\rm Read}(t)=e^{-i(-H_{\rm eff})t}
=e^{iH_{\rm eff}t}=U_{\rm int}^{\dagger}(t).
\label{eq-rydberg-time-reversal}
\end{equation}
The inverse evolution in Eq.~\eqref{eq-rydberg-time-reversal} applies to the effective dynamics in the interaction picture of $H_V=V\sum_jn_jn_{j+1}$, while the bare repulsive interaction retains its sign.
For the nearest-neighbor model, we have $e^{-iH_V\ell T}=\mathbb{I}$ at integer multiples of $T=2\pi/V$.
Choosing the preparation and decoding durations as $t=\ell T$ therefore aligns the physical and interaction-picture states at the sequence boundaries.
During a finite signal-encoding interval, choosing its duration as $\tau=\ell'T$ also cancels the residual interaction phase while the facilitation drives are off, where $\ell$ and $\ell'$ are integers.

For the interaction-based echo readout, the measurement response is
\begin{align}
  \langle X_a\rangle_{\phi,t} &= \bra{\varphi_f(\phi,t)} X_a\ket{\varphi_f(\phi,t)},
 \label{eq-rydberg-local-response}
\end{align}
where $\ket{\varphi_f(\phi,t)} = U_{\rm int}^{\dagger}(t) e^{-i \phi G}U_{\rm int}(t)V_a\ket{s}$.
For local readout in experiments, an analysis rotation $R_y(-\pi/2)=e^{i\pi Y_a/4}$, with $Y_a=-i(\sigma_a^+-\sigma_a^-)$, maps $X_a$ onto population measurement through $R_y^\dagger Z_aR_y=X_a$.

\subsection{Evaluation of Generator Distributions and Local Sensitivity}
\label{sec-methods-distributions}

Excitation-number counting gives the evolving branch's generator mean and variance.
The excitation-number distribution $P(n,t)$ of the probe state $\ket{\varphi(t)}$ and the characteristic function of $G=2N_r-N$ form a Fourier pair:
\begin{align}
\chi_t(k)&=\langle e^{ikG}\rangle_{\varphi(t)}
=\sum_{n=0}^{N}e^{ik(2n-N)}P(n,t),\nonumber\\
P(n,t)&=\int_{-\pi}^{\pi}\frac{dk}{2\pi}\,
e^{-ik(2n-N)}\chi_t(k).
\label{eq-rydberg-number-distribution}
\end{align}
Here, $n=0,\ldots,N$ labels the eigenvalues $2n-N$ of $G$, and $\langle\cdot\rangle_{\varphi(t)}$ denotes the expectation value in the probe state $\ket{\varphi(t)}$.
The full discrete probabilities determine $F_Q$ and $F_X$; Gaussian fits are used only to display the nonzero-time distributions in Fig.~\ref{fig-rydberg-mechanism}(e).
The finite-phase response in Fig.~\ref{fig-rydberg-readout}(a) is evaluated by full-state matched echo propagation, with the zero-phase slope checked against $F_X=4\langle N_r\rangle_b^2$.

\subsection{Numerical Simulations and Statistical Analysis}
\label{sec-methods-numerics}

Preparation dynamics are calculated using Chebyshev expansions of the propagator~\cite{TalEzer1984Accurate, Dobrovitski2003Efficient, Hollo2026Non-unitary, Khan2024Chebyshev}, retaining the full $2^N$-dimensional Hilbert space of the Rydberg model.
The Hamiltonian is spectrally rescaled before the expansion, with a coefficient-tail tolerance of $2\times10^{-14}$ per application.
For Fig.~\ref{fig-rydberg-mechanism}, the reflection-resolved spectrum and level statistics use $N=13$, while the $N=21$ dynamics are sampled over $0\leq\Omega t\leq80$ with spacing $0.1$.
Adjacent-gap ratios $r_n=\min(\delta_n,\delta_{n+1})/\max(\delta_n,\delta_{n+1})$, with $\delta_n=E_{n+1}-E_n$, are evaluated separately within the reflection sectors using the 10\%--80\% window of each positive-energy spectrum and then pooled.
For Fig.~\ref{fig-rydberg-readout}(a)-(c), dynamics are sampled over $0\leq\Omega t\leq40$ with spacing $0.1$.
Panels (a,b) use odd sizes $N=9,13,17,21$, while the scaling in panel (c) additionally includes $N=6,8,\ldots,22$, all evaluated at the fixed preparation time $\Omega t=40$.

\begin{acknowledgments}
X. Lin, J. Yan, and C. Zhang acknowledge support from the National Science Foundation under Grants No. PHY-2607484, No. OSI-2503230 and OSI-2228725.
C. Zu acknowledges support from the National Science Foundation under Grant No. 2514391.
\end{acknowledgments}

\bibliography{ref}

\end{document}


\title{Supplemental Material for ``Harnessing Thermalization for Quantum-Enhanced Sensing with Many-Body Scars''}
\author{Xiaoshui Lin}
\affiliation{Department of Physics, Washington University, St. Louis, Missouri 63130, USA}

\author{Jiahao Yan}
\affiliation{Department of Physics, Washington University, St. Louis, Missouri 63130, USA}

\author{Chong Zu}
\affiliation{Department of Physics, Washington University, St. Louis, Missouri 63130, USA}
\affiliation{Center for Quantum Leaps, Washington University, St. Louis, Missouri 63130, USA}

\author{Chuanwei Zhang}
\email{chuanwei.zhang@wustl.edu}
\affiliation{Department of Physics, Washington University, St. Louis, Missouri 63130, USA}
\affiliation{Center for Quantum Leaps, Washington University, St. Louis, Missouri 63130, USA}
\maketitle

This document provides the derivations and implementation details underlying sensing with coherent dynamical contrast. Section~\ref{sec-general-protocol-derivation} derives the quantum Fisher information associated with branch coherence and the corresponding local-readout sensitivity.
Section~\ref{sec-rydberg-implementation} compares the relevant imperfection scales, examines QFI generation with finite-drive and interaction-tail corrections, and discusses readout in the facilitated array.
Section~\ref{sec-dmi-scar-readout} establishes the DMI scar structure and exact finite-phase response. Section~\ref{sec-robustness-locality} examines locality constraints and robustness against scar-breaking perturbations.
Finally, Sec.~\ref{sec-experimental-implementations} discusses quantum Fisher information generation in an ideal engineered NV-center ensemble and a digital protocol for probe preparation and local readout using CZ gates and local rotations.

\tableofcontents
\clearpage

\section{Derivation for the general sensing protocol}
\label{sec-general-protocol-derivation}

We consider a closed system of $N$ interacting spins governed by a preparation Hamiltonian $H$, with $\hbar=1$.
The Hamiltonian supports a nonthermal product reference state $\ket{s}=\bigotimes_{j=1}^{N}\ket{s_j}$ in its scar subspace.
This reference is a simultaneous eigenstate of $H$ and the Hermitian signal generator $G$
\begin{equation*}
H\ket{s}=0,\qquad G\ket{s}=g_s\ket{s},\qquad G=\sum_{j=1}^{N}G_j.
\end{equation*}
Here, the reference energy is set to zero, and $G_j$ acts on site $j$ with a norm that is independent of $N$.
The reference may be a scar eigenstate or a product superposition within a degenerate scar subspace.
These conditions make it stationary during evolution and give it a definite response to phase encoding.

For the locally seeded protocol, an addressed unitary at site $a$ creates a coherent superposition of $\ket{s}$ and a normalized product state $\ket{d_a}$ that differs only at that site and satisfies $\langle s|d_a\rangle=0$.
With reference weight $0\leq p\leq1$ and controlled relative phase $\kappa$, the initial state and subsequent evolution are
\begin{equation*}
\ket{\psi_{\rm int}}=\sqrt p\ket{s}+e^{-i\kappa}\sqrt{1-p}\ket{d_a},
\qquad U(t)=e^{-iHt},\qquad \ket{b(t)}=U(t)\ket{d_a}.
\end{equation*}
The initial superposition remains separable, and its two components differ in their expectation value of $G$ by at most $O(1)$. The common unitary leaves $\ket{s}$ unchanged and preserves $\langle s|b(t)\rangle=0$. The seed can spread through the interacting system, allowing observables within $\ket{b(t)}$ to relax while the full probe remains coherent. Amplifying the initial contrast requires $G$ to be nonconserved by $H$.

After preparation for time $t$, a dimensionless signal phase $\phi$ is encoded through $e^{-i\phi G}$. The first subsection derives the quantum Fisher information (QFI) for arbitrary $p$ and $\kappa$, suppressing the time argument of $\ket{b(t)}$ at encoding. For the local-readout protocol, we specialize to $p=1/2$ and $\kappa=-\pi/2$, apply the matched inverse $U^\dagger(t)$ after encoding, and measure a Hermitian single-site observable $M$ at the seed site. Its required exchange action on $\ket{s}$ and $\ket{d_a}$ is specified in the zero-signal-response derivation below.

\subsection{Quantum Fisher information from coherent branch contrast}

At the encoding time, the preparation defined above gives the pure state
\begin{equation}
\ket{\psi}=U(t)\ket{\psi_{\rm int}}
=\sqrt p\ket{s}+e^{-i\kappa}\sqrt{1-p}\ket{b},
\qquad \langle s|b\rangle=0,
\label{supeq-coherent-branches}
\end{equation}
where $\ket b=\ket{b(t)}$, $p$ and $\kappa$ are the preparation parameters defined above, and $G\ket{s}=g_s\ket{s}$. At this fixed preparation time, define $\mu_b=\langle b|G|b\rangle$, $\sigma_b^2=\langle b|G^2|b\rangle-\mu_b^2$, and $\delta g=g_s-\mu_b$, suppressing their time arguments. The reference eigenvalue condition gives $\langle s|G|b\rangle=\langle s|G^2|b\rangle=0$. The first two moments are therefore
\begin{align}
\langle G\rangle_\psi&=pg_s+(1-p)\mu_b,\nonumber\\
\langle G^2\rangle_\psi&=pg_s^2+(1-p)(\mu_b^2+\sigma_b^2).
\label{supeq-branch-moments}
\end{align}
For phase encoding $e^{-i\phi G}$, the pure-state QFI is
\begin{equation}
F_Q[\ket{\psi},G]=4\operatorname{Var}_\psi(G)
=4(1-p)\sigma_b^2+4p(1-p)(\delta g)^2.
\label{supeq-branch-qfi}
\end{equation}
The two terms quantify the fluctuations within the relaxing branch and the separation between the branch means.
For fixed branch states, the contrast contribution is maximal at $p=1/2$, as used in the main text.

Removing only the relative branch coherence produces
\begin{equation}
\rho_{\rm mix}=p\proj{s}+(1-p)\proj{b}.
\label{supeq-branch-mixture}
\end{equation}
This mixture has the same moments in Eq.~\eqref{supeq-branch-moments} as the coherent state. Its QFI follows from the mixed-state spectral expression~\cite{Pezze2018Quantum},
\begin{equation}
F_Q[\rho,G]=2\sum_{m,n:\,\lambda_m+\lambda_n>0}
\frac{(\lambda_m-\lambda_n)^2}{\lambda_m+\lambda_n}
|\langle m|G|n\rangle|^2,
\label{supeq-mixed-qfi}
\end{equation}
where $\rho=\sum_m\lambda_m\proj{m}$. Since $G\ket{s}=g_s\ket{s}$, the only contributions for $\rho_{\rm mix}$ connect $\ket{b}$ to states orthogonal to both occupied branches. Consequently,
\begin{equation}
F_Q[\rho_{\rm mix},G]=4(1-p)\sigma_b^2.
\label{supeq-incoherent-qfi}
\end{equation}
The macroscopic contrast term disappears even though the variance is unchanged.
This highlights the importance of coherence for quantum sensing advantages.

\subsection{General zero-signal response}
\label{sec-general-zero-signal-response}

We focus on the small-signal limit $\phi\to0$, with system size $N$ and preparation time $t$ held fixed.
For $p=1/2$ and $\kappa=-\pi/2$, the initial state is $\ket{\psi_{\rm int}}=(\ket{s}+i\ket{d_a})/\sqrt2$.
Let $\mathcal H_{\rm L}=\operatorname{span}\{\ket{s},\ket{d_a}\}$ and $\mathcal H_{\perp}=\mathcal H_{\rm L}^{\perp}$ denote the initial two-state subspace and its orthogonal complement, with projectors
\begin{equation}
P_{\rm L}=\proj{s}+\proj{d_a},\qquad Q_{\rm L}=I-P_{\rm L},\qquad P_{\rm L}\ket{\psi_{\rm int}}=\ket{\psi_{\rm int}}.
\label{supeq-readout-subspaces}
\end{equation}
The Hermitian single-site observable $M$ at the seeded site $a$ is chosen to satisfy
\begin{equation}
M\ket{s}=\ket{d_a},\qquad M\ket{d_a}=\ket{s}.
\label{supeq-general-exchange}
\end{equation}
These relations also give $\ket{\psi_{\rm int}}=e^{i\pi M/4}\ket{s}$.
Together with Hermiticity, they imply
\begin{align}
P_{\rm L}MP_{\rm L}&=\ket{s}\bra{d_a}+\ket{d_a}\bra{s},\qquad P_{\rm L}MQ_{\rm L} = Q_{\rm L}MP_{\rm L}=0,\qquad M^2P_{\rm L}=P_{\rm L}.
\label{supeq-readout-blocks}
\end{align}
In particular, the measurement does not couple $\mathcal H_{\rm L}$ to $\mathcal H_{\perp}$.
The state after signal encoding and matched decoding is
\begin{align}
\ket{\psi_f(\phi,t)} &=U^\dagger(t)e^{-i\phi G}U(t)\ket{\psi_{\rm int}} =e^{-i\phi\widetilde G(t)}\ket{\psi_{\rm int}},\qquad \widetilde G(t) = U^\dagger(t)G U(t).
\label{supeq-decoded-generator}
\end{align}
At $\phi=0$, the echo restores $\ket{\psi_{\rm int}}$ exactly.
At non-zero but small signal, $|\phi| \ll 1$, we can Taylor expand the final state as 
\begin{equation}
  \ket{\psi_f(\phi,t)} \simeq \ket{\psi_{\rm int}} - i \phi \widetilde G(t) \ket{\psi_{\rm int}} =\frac{\ket{s}+i\ket{d_a}}{\sqrt2} - i \phi \frac{\widetilde G(t) \ket{s}+i \widetilde G(t)\ket{d_a}}{\sqrt2}.
  \label{eq-si-final-state}
\end{equation}
Using $U(t)\ket{s}=\ket{s}$, $G\ket{s}=g_s\ket{s}$, and $U(t)\ket{d_a}=\ket{b(t)}$, we obtain
\begin{equation}
 \widetilde G(t)\ket{s} = g_s\ket{s}, \qquad  \widetilde G(t)\ket{d_a}= (P_{\rm L} + Q_{\rm L})\widetilde G(t)\ket{d_a} = \mu_b(t)\ket{d_a}+\ket{\eta(t)},   
\end{equation}
with $\bra{d_a}\widetilde G(t)\ket{d_a} =\bra{b(t)}G\ket{b(t)}=\mu_b(t)$ and $\ket{\eta(t)} =Q_{\rm L}\widetilde G(t)\ket{d_a} =U^\dagger(t)[G-\mu_b(t)]\ket{b(t)}$.
Here, $\ket{d_a}$ is within the initial two-state space while $\ket{\eta(t)}$ is outside.
Using those expressions, we further decompose the state in Eq. \eqref{eq-si-final-state} as 
\begin{align}
   (P_{\rm L} + Q_{\rm L})\ket{\psi_f(\phi,t)} &\simeq \frac{(1- i\phi g_s)\ket{s}+i(1 - i \phi \mu_b(t))\ket{d_a}}{\sqrt2} +\frac{\phi}{\sqrt{2}} \ket{\eta(t)} \nonumber \\
   & \simeq e^{-i \phi \mu_b(t)} \frac{e^{-i \phi(g_s - \mu_b(t))} \ket{s}+ i \ket{d_a}}{\sqrt2} + \frac{\phi}{\sqrt{2}} \ket{\eta(t)}. 
\label{supeq-readout-sector-expansion}
\end{align}

Equation~\eqref{supeq-readout-sector-expansion} separates the final state into components in $\mathcal H_{\rm L}$ and $\mathcal H_{\perp}$, with omitted terms of order $O(\phi^2)$ at fixed $N$ and $t$.
Within $\mathcal H_{\rm L}$, removing the overall phase $e^{-i\phi\mu_b(t)}$ gives the leading state
\begin{equation}
\ket{\chi_{\rm L}(\phi,t)}
=\frac{e^{-i\phi\delta g(t)}\ket{s}+i\ket{d_a}}{\sqrt2},
\qquad \delta g(t)=g_s-\mu_b(t).
\label{supeq-ramsey-state}
\end{equation}
This is a two-level Ramsey interferometer: the two components accumulate a relative phase $\phi\,\delta g(t)$, whose response to the signal is $\delta g(t)$.
On the effective Bloch sphere with $\ket{s}$ and $\ket{d_a}$ as its poles, this phase rotates the initial $+y$ Bloch vector about $z$.
Measuring the equatorial quadrature $X_{\rm L}=\ket{s}\bra{d_a}+\ket{d_a}\bra{s}$ gives the ideal Ramsey fringe
\begin{equation}
\bra{\chi_{\rm L}(\phi,t)}X_{\rm L}\ket{\chi_{\rm L}(\phi,t)}
=-\sin[\phi\,\delta g(t)],
\label{supeq-ramsey-fringe}
\end{equation}
with zero-signal slope of magnitude $|\delta g(t)|$.

To access this Ramsey response, the readout must act as $X_{\rm L}$ within $\mathcal H_{\rm L}$ without coupling it to $\mathcal H_{\perp}$.
The single-site observable $M$ satisfies both requirements by Eq.~\eqref{supeq-readout-blocks}.
In particular, since $P_{\rm L}\ket{\eta(t)}=0$,
\begin{equation}
\bra{\chi_{\rm L}(\phi,t)}M\ket{\eta(t)}
=\bra{\chi_{\rm L}(\phi,t)}P_{\rm L}MQ_{\rm L}\ket{\eta(t)}=0.
\label{supeq-readout-cross-term-zero}
\end{equation}
Thus the complementary component in Eq.~\eqref{supeq-readout-sector-expansion} has no contribution linear in $\phi$ to the readout.
Writing the exact projected states as $\ket{\psi_P}=P_{\rm L}\ket{\psi_f(\phi,t)}$ and $\ket{\psi_Q}=Q_{\rm L}\ket{\psi_f(\phi,t)}$, the expectation separates exactly as
\begin{equation}
\langle M\rangle_\phi
=\bra{\psi_P}M\ket{\psi_P}+\bra{\psi_Q}M\ket{\psi_Q}.
\label{supeq-readout-sector-decomposition}
\end{equation}
The second term starts at quadratic order:
\begin{align}
\bra{\psi_Q}M\ket{\psi_Q}
&=\frac{\phi^2}{2}\bra{\eta(t)}M\ket{\eta(t)}+O(\phi^3),\qquad \big|\bra{\eta(t)}M\ket{\eta(t)}\big|\leq \|M\|\,\sigma_b^2(t).
\label{supeq-complement-readout-order}
\end{align}
Here $\langle\eta(t)|\eta(t)\rangle=\sigma_b^2(t)$ follows from the definition of $\ket{\eta(t)}$.
The $O(\phi^2)$ corrections to the projected state also leave the linear response unchanged.
Consequently, the full readout retains the Ramsey response to first order:
\begin{equation}
\langle M\rangle_\phi
=-\phi\,\delta g(t)+O(\phi^2).
\label{supeq-subspace-readout-response}
\end{equation}
At $\phi=0$, the echo restores $\ket{\psi_{\rm int}}$ exactly, giving zero mean and unit variance for $M$.
Together with the linear response above, this yields the exact zero-signal identities
\begin{align}
\langle M\rangle_0&=0,\qquad (\Delta M)_0^2=1,\nonumber\\
\left.\partial_\phi\langle M\rangle_\phi\right|_0
&=i\bra{\psi_{\rm int}}[\widetilde G(t),M]\ket{\psi_{\rm int}}
=-\delta g(t).
\label{supeq-general-slope-noise}
\end{align}
The slope is exact even when $\sigma_b^2(t)\ne0$, because the complementary-subspace corrections enter only at higher order in $\phi$.
For nonzero contrast, error propagation yields
\begin{equation}
(\Delta\phi)_0=\frac{1}{|\delta g(t)|},\qquad
F_M\equiv\frac{1}{(\Delta\phi)_0^2}=[\delta g(t)]^2.
\label{supeq-general-sensitivity}
\end{equation}
Thus, the local readout recovers the contrast contribution to the QFI of the balanced probe state in Eq.~\eqref{supeq-branch-qfi}.
Its efficiency relative to the full QFI, $F_Q=2\sigma_b^2+(\delta g)^2$, is
\begin{equation}
\frac{F_M}{F_Q}
=\frac{(\delta g)^2}{(\delta g)^2+2\sigma_b^2}.
\label{supeq-readout-efficiency}
\end{equation}
For $|\delta g|\propto N$ and $\sigma_b^2=O(N)$, this ratio approaches unity, so the local readout recovers the leading QFI.

\section{Experimental imperfections in the facilitated Rydberg atom array}
\label{sec-rydberg-implementation}

The leading imperfections are corrections from finite $\Omega/V$ and interactions beyond nearest neighbors, followed by Rydberg-state decay on a much slower timescale.
Below, we therefore only consider the first two effects.

\subsection{Finite-drive corrections and quantum Fisher information dynamics}
\label{sec-rydberg-coherent-corrections}

We use open boundaries and equal real drive amplitudes $\tilde\Omega=\tilde\Omega'=\Omega$, where $\Omega$ is the Hamiltonian matrix element used in the main text.
Including the residual interactions beyond nearest neighbors, the physical two-tone preparation Hamiltonian is
\begin{align}
\mathcal H(u)&=H_V+H_{\rm tail}+D(u),\qquad
H_V=V\sum_{j=1}^{N-1}n_jn_{j+1},\qquad D(u)=\Omega\sum_{j=1}^{N}\left[(e^{-iVu}+e^{-2iVu})\sigma_j^++\mathrm{H.c.}\right],
\label{supeq-rydberg-full-drive}
\end{align}
where $\sigma_j^+=\ket r_j\bra g$, $n_j=\ket r_j\bra r$, and $u$ denotes the continuously running drive time.
For a uniformly spaced array with repulsive van der Waals interactions~\cite{Bernien2017Probing},
\begin{equation}
H_{\rm tail}=\sum_{r=2}^{N-1}V_r\sum_{j=1}^{N-r}n_jn_{j+r},\qquad
V_r=\frac{C_6}{(ra)^6}=\frac{V}{r^6},\qquad
H_{\rm NNN}=\frac{V}{64}\sum_{j=1}^{N-2}n_jn_{j+2},
\label{supeq-rydberg-interaction-tail}
\end{equation}
where $a$ is the lattice spacing and $V=C_6/a^6$.
The tail commutes with $H_V$ and survives in its interaction picture, producing configuration-dependent detunings of the facilitated flips.
In particular, $V_2=V/64$, from which we find increasing $V/\Omega$ suppresses off-resonant flips but increases the residual interaction shifts relative to the facilitated drive.
To derive the effective model, we introduce projectors onto the number of excited nearest neighbors,
\begin{align}
\Pi_j^{(0)}&=(1-n_{j-1})(1-n_{j+1}),\qquad
\Pi_j^{(1)}=n_{j-1}(1-n_{j+1})+(1-n_{j-1})n_{j+1}=P_j,\nonumber\\
\Pi_j^{(2)}&=n_{j-1}n_{j+1}=P_j',\qquad
A_q=\sum_j\Pi_j^{(q)}\sigma_j^+,
\label{supeq-rydberg-neighbor-projectors}
\end{align}
with $n_0=n_{N+1}=0$ and $q=0,1,2$.
In the interaction picture of $H_V$, we write $H_I(u)=\sum_{m=-2}^{2}K_m e^{imVu}$, with $K_{-m}=K_m^\dagger$ and
\begin{align}
K_0&=H_{\rm eff}+H_{\rm tail},\qquad
H_{\rm eff}=\Omega(A_1+A_2+\mathrm{H.c.}),\nonumber\\
K_1&=\Omega(A_2+A_0^\dagger+A_1^\dagger),\qquad
K_2=\Omega A_0^\dagger.
\label{supeq-rydberg-fourier-components}
\end{align}
Thus the residual interactions already enter the static Fourier component.
The next-order van Vleck Hamiltonian is~\cite{Eckardt2015HighFrequency}
\begin{align}
\delta H &=\frac{[K_1,K_{-1}]}{V}+\frac{[K_2,K_{-2}]}{2V} =\frac{\Omega^2}{V}\sum_j
\left(\Pi_j^{(2)}-\Pi_j^{(1)}-\frac32\Pi_j^{(0)}\right)Z_j \nonumber \\
&\quad + \frac{\Omega^2}{V}\sum_{j=1}^{N-1}
\bigg[(n_{j-1}+n_{j+2})
\left(\sigma_j^+\sigma_{j+1}^++\mathrm{H.c.}\right)-\frac12(1+n_{j-1})(1+n_{j+2})
\left(\sigma_j^+\sigma_{j+1}^-+\mathrm{H.c.}\right)\bigg].
\label{supeq-rydberg-next-order}
\end{align}
Combining these contributions, the static forward Hamiltonian in the interaction picture of $H_V$ is, to this order,
\begin{equation}
H_1=H_{\rm eff}+H_{\rm tail}+\delta H.
\label{supeq-rydberg-corrected-hamiltonian}
\end{equation}

\begin{figure}[!htb]
\centering
\includegraphics[width=0.99\linewidth]{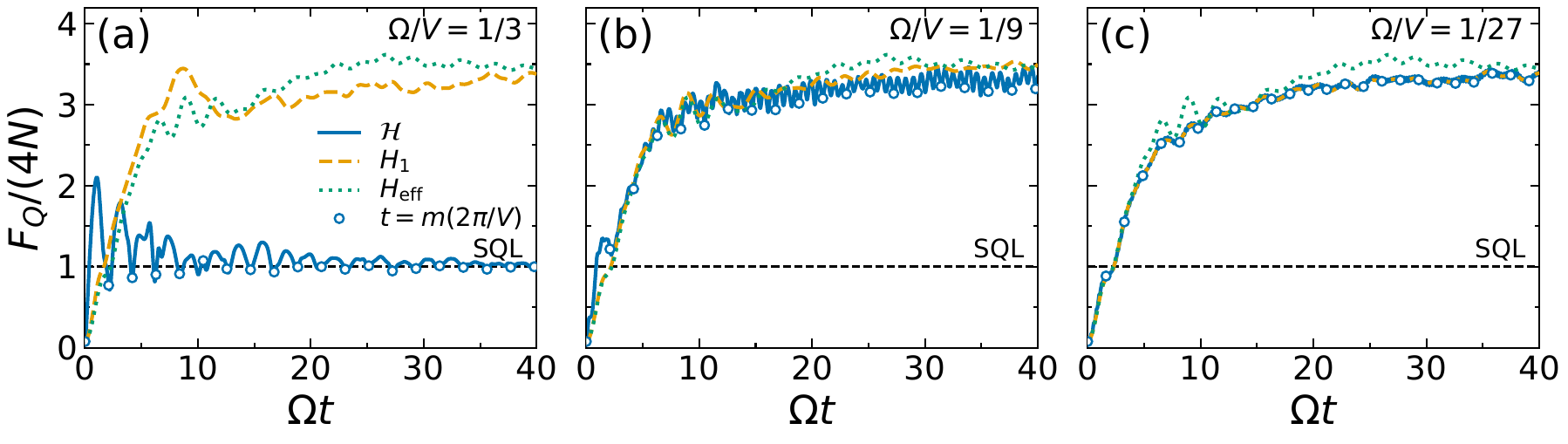}
\caption{QFI generation in the presence of finite-drive corrections and interaction tails.
The SQL-normalized QFI $F_Q/(4N)$ is shown for an open chain of $N=13$ atoms at (a) $\Omega/V=1/3$, (b) $1/9$, and (c) $1/27$.
Blue solid curves are obtained from the full two-tone Hamiltonian $\mathcal H(u)$; gold dashed curves use $H_1=H_{\rm eff}+H_{\rm tail}+\delta H$; green dotted curves show the ideal $H_{\rm eff}$ dynamics.
Open circles mark a subset of the full-model results at integer drive periods $t=m(2\pi/V)$, with integer $m$.
Black dashed lines indicate the SQL.
All curves start from $\ket{\varphi_{\rm int}}=(\ket{s}+iX_a\ket{s})/\sqrt2$, with a central seed and $G=\sum_jZ_j$.
The full and next-order models retain interactions at all pair separations.}
\label{supfig-rydberg-imperfect-qfi}
\end{figure}

We quantify resource generation before signal encoding using the initial probe state $\ket{\varphi_{\rm int}}=e^{i\pi X_a/4}\ket{s}=(\ket{s}+iX_a\ket{s})/\sqrt2$, where $\ket{s}=\ket g^{\otimes N}$ and $a$ is the central site.
For each preparation model, the QFI of the evolved pure state $\ket{\psi_p(t)}$ with respect to $G=\sum_jZ_j$ is
\begin{equation}
F_Q(t)=4\left[\langle G^2\rangle_{\psi_p(t)}-\langle G\rangle_{\psi_p(t)}^2\right],\qquad
\mathcal G_Q(t)=\frac{F_Q(t)}{4N}.
\label{supeq-rydberg-corrected-qfi}
\end{equation}
Here $\mathcal G_Q>1$ indicates a QFI above the SQL; its accessibility to a concrete measurement is addressed in Sec.~\ref{sec-rydberg-imperfections}.
We compare the full time-dependent Hamiltonian $\mathcal H(u)$, the next-order model $H_1$, and the ideal model $H_{\rm eff}$ for $N=13$, $\Omega/V=1/3,1/9,1/27$, and $0\leq\Omega t\leq40$.
The full evolution retains all pair interactions $V/|i-j|^6$ and both drive components, without expanding in $\Omega/V$ or projecting onto a restricted subspace.
It is integrated with an adaptive eighth-order Runge--Kutta method in the interaction picture of $H_V$, while the static models are propagated using a Chebyshev expansion.
Because $[H_V,G]=0$, the interaction-picture transformation leaves the QFI unchanged.

Fig.~\ref{supfig-rydberg-imperfect-qfi} shows that at $\Omega/V=1/3$ the full-model QFI approaches the SQL at late times, whereas $H_1$ predicts a sustained enhancement, indicating that this truncation is insufficient in that regime.
For $\Omega/V=1/9$ and $1/27$, the full model retains a substantial enhancement throughout the late-time interval shown.
At $\Omega/V=1/27$, $H_1$ closely reproduces the QFI buildup and late-time values of the full model, motivating its use to investigate readout with coherent corrections.

\subsection{Readout from site-resolved detection}
\label{sec-rydberg-imperfections}
\label{sec-rydberg-readout-imperfect}

\begin{figure}[!htb]
\centering
\includegraphics[width=0.65\linewidth]{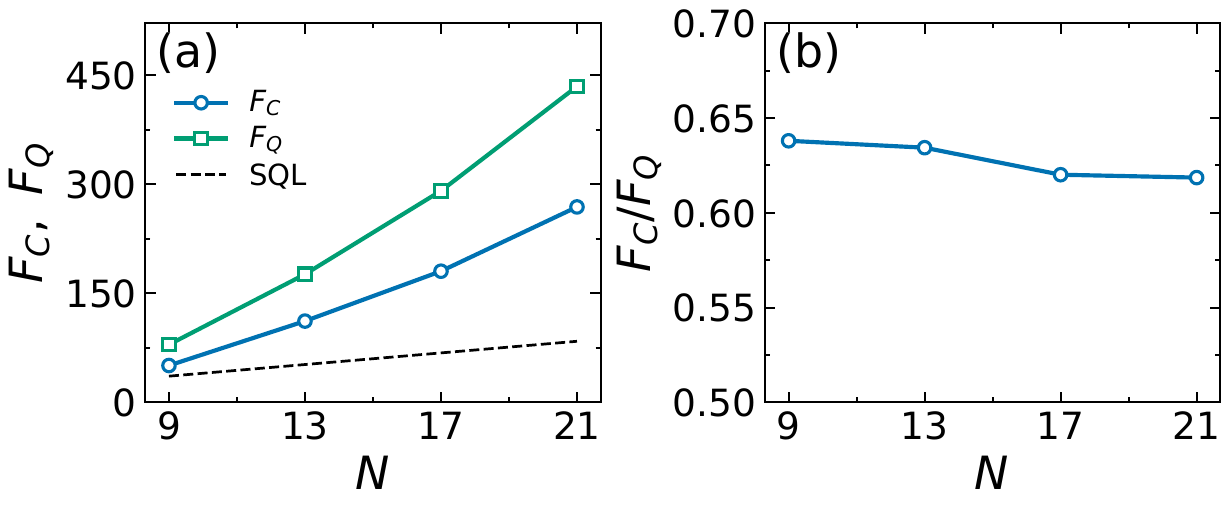}
\caption{Finite-size dependence of site-resolved readout.
(a) Classical Fisher information $F_C$ extracted from the complete joint outcome distribution (blue circles), compared with the quantum Fisher information $F_Q$ of the prepared states (green squares); the dashed line is the SQL, $4N$.
(b) Extraction efficiency $F_C/F_Q$ for the same probe states and analysis settings.
Open markers show $N=9,13,17,21$ with open boundaries, $\Omega/V=1/27$, and preparation time $\Omega t=40$ under $H_1=H_{\rm eff}+H_{\rm tail}+\delta H$.
The initial probe is $(\ket{s}+iX_a\ket{s})/\sqrt2$, with a central seed and $G=\sum_jZ_j$.
All atoms are measured along a common equatorial axis $M_\theta=\cos\theta X+\sin\theta Y$, optimized separately for each size at $\phi=0$ and held fixed during signal estimation.
Connecting lines are guides to the eye.}
\label{supfig-rydberg-readout-scaling}
\end{figure}

Here we consider a readout route that uses spatially resolved, in-situ detection of individual atoms and the full joint distribution of their outcomes.
After probe preparation, the drives are switched off and the atoms are coherently separated to suppress interaction shifts during subsequent single-atom operations.
For prescribed trajectories, the remaining internal-state Hamiltonian has the form
\begin{equation}
H_{\rm sep}(u)=\sum_{i<j}V_{ij}(u)n_i n_j+\sum_j\Delta_j(u)n_j,\qquad
[H_{\rm sep}(u),G]=0.
\label{supeq-rydberg-separation}
\end{equation}
The resulting unitary $U_{\rm sep}$ preserves the entire distribution of $G$ and hence $F_Q[U_{\rm sep}\ket{\psi_p(t)},G]=F_Q[\ket{\psi_p(t)},G]$.
Thus the branch contrast and the available QFI survive coherent separation, although configuration-dependent phases can change the optimal readout basis.
This step assumes transport that preserves coherence between the ground and Rydberg components, without unobserved motional entanglement or decay.

A phase-controlled $\pi$ pulse then transfers $\ket r$ to an auxiliary ground state $\ket{g'}$ while leaving $\ket g$ unchanged~\cite{Wilk2010Entanglement}.
Writing this coherent mapping as $W=\bigotimes_jW_j$, we have
\begin{equation}
W_j\ket g_j=\ket g_j,\qquad W_j\ket r_j=e^{i\chi_j}\ket{g'}_j,\qquad
G_g=\sum_j\left(\ket{g'}_j\bra{g'}-\ket g_j\bra g\right),\qquad W^\dagger G_gW=G.
\label{supeq-rydberg-ground-mapping}
\end{equation}
The mapping phases $\chi_j$ are included in the calibration of the analysis pulses, and residual interaction shifts during transfer must be small compared with its Rabi frequency.
If the target signal produces a differential energy shift between $\ket g$ and $\ket{g'}$, it can be encoded after the mapping as $e^{-i\phi G_g}$, with the same phase QFI.
For a signal coupled specifically to the Rydberg level, encoding instead takes place after separation and before $W$; the physical field-to-phase conversion is set by the chosen sensing levels.

Local SU(2) analysis rotations $R_{\rm an}=\bigotimes_jR_j$, implemented within the ground-state manifold, are followed by state-selective fluorescence detection or state-selective removal and imaging~\cite{Wilk2010Entanglement}.
For ground-state encoding, each repetition yields a spatially resolved binary string $\boldsymbol m=(m_1,\ldots,m_N)$ with
\begin{align}
p_{\boldsymbol m}(\phi)
&=\left|\bra{\boldsymbol m}R_{\rm an}e^{-i\phi G_g}WU_{\rm sep}\ket{\psi_p(t)}\right|^2,\quad F_C=\left.\sum_{\boldsymbol m}\frac{[\partial_\phi p_{\boldsymbol m}(\phi)]^2}{p_{\boldsymbol m}(\phi)}\right|_{\phi=0},\qquad
\eta=\frac{F_C}{F_Q},\qquad \xi_{\rm joint}^2=\frac{4N}{F_C}.
\label{supeq-rydberg-joint-readout}
\end{align}
Here $\ket{\boldsymbol m}$ is a product of $\ket g$ and $\ket{g'}$, $\eta$ quantifies the fraction of QFI accessed by the chosen measurement, and $\xi_{\rm joint}^2<1$ indicates sensitivity beyond the SQL for locally efficient estimation.
The analysis rotations allow the two coherent branches to contribute to the same outcomes, converting their relative phase into changes of the joint probabilities.
Keeping the full spatial patterns retains correlations that are discarded by single-site averages or by the total population alone~\cite{Nolan2017Optimal}.
This readout uses detection at every site and can access part of the prepared resource without an exact many-body reversal.

We evaluate the finite-size dependence for $N=9,13,17,21$ at $\Omega/V=1/27$ and $\Omega t=40$, using the probe states prepared by $H_1$.
For this numerical benchmark, we set $U_{\rm sep}=\mathbb I$ and assume ideal coherent mapping with calibrated single-atom phases and ideal analysis pulses.
Finite-motion phases and measurement imperfections are therefore not included in the calculation.
No interaction decoder is applied: every atom is measured along the same equatorial axis $M_\theta=\cos\theta X+\sin\theta Y$.
The common angle $\theta$ is optimized separately for each size at $\phi=0$ and then held fixed during signal estimation.
We calculate $F_C$ from the complete joint outcome distribution and its analytic phase derivative, without discarding rare outcomes.
Fig.~\ref{supfig-rydberg-readout-scaling}(a) shows that the accessible information exceeds the SQL for all four sizes.
At $N=21$, we obtain $F_C\simeq268.89$ and $F_C/(4N)\simeq3.20$, corresponding to a $5.05\,\mathrm{dB}$ enhancement.
The extraction efficiency in Fig.~\ref{supfig-rydberg-readout-scaling}(b) decreases mildly from $F_C/F_Q\simeq0.638$ at $N=9$ to $0.619$ at $N=21$.
Thus the joint distribution retains a substantial fraction of the prepared QFI over the sizes studied.

\section{Sensing protocol in the spin-1 Dzyaloshinskii-Moriya interaction model}
\label{sec-dmi-scar-readout}

We derive the exact Dicke manifold for the generalized spin-1 Dzyaloshinskii-Moriya interaction (DMI) model and its restricted spectrum-generating algebra~\cite{Dooley2021Robust, Moudgalya2020EtaPairing}. We use the main-text notation $J_j^\alpha$ for physical spin-1 operators, with $J_j^\pm=J_j^x\pm iJ_j^y$, and set $\hbar=1$:
\begin{equation}
H_D=\sum_{j<k}K_{jk}h_{jk},\qquad
h_{jk}=J_j^xJ_k^y-J_j^yJ_k^x
=\frac{i}{2}\left(J_j^+J_k^--J_j^-J_k^+\right).
\label{supeq-general-dmi}
\end{equation}
Each oriented bond is counted once, and $K_{jk}$ is real. The results below hold for arbitrary coupling strengths and site structure.

\subsection{Collective raising operator and normalized Dicke states as many-body scar state}

For a spin-1 particle, define the embedded pseudospin operators
\begin{equation}
q_j^+=\frac{(J_j^+)^2}{2}=(\ket{+1}\bra{-1})_j,\qquad
q_j^-=(q_j^+)^\dagger,\qquad
q_j^z=\frac{J_j^z}{2}.
\label{supeq-embedded-pseudospin}
\end{equation}
They obey $[q_j^+,q_j^-]=2q_j^z$ and $[q_j^z,q_j^\pm]=\pm q_j^\pm$, and annihilate $\ket0_j$. Thus $\ket{\pm1}_j$ carry a spin-$1/2$ representation, while $\ket0_j$ is a pseudospin singlet.
Following the main text, the collective raising and lowering operators are $A^\pm=\sum_jq_j^\pm=\tfrac12\sum_j(J_j^\pm)^2$. Together with $J_z/2=\sum_jq_j^z$, where $J_z=\sum_jJ_j^z$, they obey the same $\mathfrak{su}(2)$ algebra.
Starting from $\ket{\Downarrow}=\ket{-1}^{\otimes N}$, repeated application of $A^+$ generates
\begin{equation}
\ket{D_n}=
\frac{(A^+)^n\ket{\Downarrow}}{n!\sqrt{\binom{N}{n}}}
=\binom{N}{n}^{-1/2}
\sum_{\substack{A\subseteq\{1,\ldots,N\}\\ |A|=n}}
\bigotimes_{j\in A}\ket{+1}_j
\bigotimes_{j\notin A}\ket{-1}_j,
\qquad n=0,\ldots,N.
\label{supeq-dicke-states}
\end{equation}
Since $(q_j^+)^2=0$ and operators at distinct sites commute, each configuration with $n$ spins in $\ket{+1}$ appears $n!$ times in $(A^+)^n\ket{\Downarrow}$. The $\binom{N}{n}$ configurations are orthogonal, giving the normalization in Eq.~\eqref{supeq-dicke-states}. The resulting ladder relations are
\begin{equation}
A^+\ket{D_n}=\sqrt{(n+1)(N-n)}\,\ket{D_{n+1}},
\qquad
J_z\ket{D_n}=(2n-N)\ket{D_n},
\label{supeq-dicke-ladder}
\end{equation}
with $A^+\ket{D_N}=0$.
Each $\ket{D_n}$ has no $\ket0$ occupation. Across a bipartition into $N_A$ and $N_B$ sites, its Schmidt rank is at most $\min(N_A,N_B)+1$, giving an entanglement entropy bounded by $\ln[\min(N_A,N_B)+1]$. This subextensive entanglement distinguishes the Dicke states from thermal bulk eigenstates.

\subsection{Scar reference and local-readout protocol}
\label{sec-single-site-readout}

We consider a reference state of
\begin{equation}
\ket{s}=\ket{Q_x^+}^{\otimes N}
=2^{-N/2}\sum_{n=0}^N\sqrt{\binom{N}{n}}\,\ket{D_n}.
\label{supeq-reference-dicke-expansion}
\end{equation}
Here $\ket{Q_x^+}=(\ket{+1}+\ket{-1})/\sqrt2$. It follows that $H_D\ket{s}=0$ and $e^{-iH_Dt}\ket{s}=\ket{s}$.
We chose sensing generator as
\begin{equation*}
G=\frac{A^++A^-}{2}
=\frac12\sum_j\left(\ket{+1}\bra{-1}+\ket{-1}\bra{+1}\right)_j.
\end{equation*}
It satisfies $G\ket{s}=g_s\ket{s}$ with $g_s=N/2$, connecting this construction to Sec.~\ref{sec-general-protocol-derivation}.
At fixed preparation time $t$, write $U=U_{\rm int}(t)=e^{-iH_Dt}$. The local pulse $V_a=e^{i(\pi/4)J_a^x}$ prepares
\begin{equation}
\ket{\varphi_{\rm int}}=\frac{\ket{s}+i\ket{d_a}}{\sqrt2},
\qquad
\ket{d_a}=\ket0_a\bigotimes_{j\ne a}\ket{Q_x^+}_j,
\label{supeq-readout-initial}
\end{equation}
where $\langle s|d_a\rangle=0$. The amplified probe is $\ket{\varphi(t)}=U\ket{\varphi_{\rm int}}=(\ket{s}+i\ket{b(t)})/\sqrt2$, where $\ket{b(t)}=U\ket{d_a}$.
We follow the main-text state notation: $\ket{\varphi_{\rm int}}$ and $\ket{\varphi(t)}$ are the states $\ket{\psi_{\rm int}}$ and $\ket\psi$ of Sec.~\ref{sec-general-protocol-derivation} for $p=1/2$ and $\kappa=-\pi/2$.
The physical spin-1 operator satisfies $J^x\ket{Q_x^+}=\ket0$ and $J^x\ket0=\ket{Q_x^+}$. Thus the measured operator $M_a=J_a^x$, which realizes $M$ in Sec.~\ref{sec-general-protocol-derivation}, exchanges the initial branches:
\begin{equation}
M_a\ket{s}=\ket{d_a},\qquad M_a\ket{d_a}=\ket{s},\qquad
M_a^2\ket{s}=\ket{s},\qquad M_a^2\ket{d_a}=\ket{d_a}.
\label{supeq-readout-exchange}
\end{equation}
The collective physical-spin rotation $\mathcal C=e^{-i\pi\sum_jJ_j^x}$ leaves each $J_j^x$ unchanged and reverses each $J_j^y$. Every DMI bond therefore changes sign, giving
\begin{equation}
\mathcal C H_D\mathcal C^\dagger=-H_D,
\qquad
U_{\rm Read}=\mathcal C U\mathcal C^\dagger=U^\dagger.
\label{supeq-readout-reversal}
\end{equation}
With the same interaction duration for amplification and decoding, the final state after encoding is
\begin{equation}
\ket{\varphi_f(\phi)}=U^\dagger e^{-i\phi G}U\ket{\varphi_{\rm int}}
=e^{-i\phi\widetilde G}\ket{\varphi_{\rm int}},
\qquad \widetilde G=U^\dagger G U.
\label{supeq-readout-final}
\end{equation}
In particular, $\widetilde G\ket{s}=g_s\ket{s}$ and $\ket{\varphi_f(0)}=\ket{\varphi_{\rm int}}$.

To evaluate the local readout, define $M_{a,\phi}=e^{i\phi\widetilde G}M_a e^{-i\phi\widetilde G}$. The parity $\Pi=(-1)^{\hat N_0}$, with $\hat N_0=\sum_j(\ket0\bra0)_j$, satisfies $[\Pi,H_D]=[\Pi,G]=0$ and $\Pi M_a\Pi=-M_a$. Since $\ket{s}$ and $\ket{d_a}$ have opposite parity, both diagonal matrix elements of $M_{a,\phi}$ vanish. Using $\widetilde G\ket{s}=g_s\ket{s}$ and $\bra{s}M_a=\bra{d_a}$, the remaining interference term gives
\begin{align}
\langle M_a\rangle_{\phi,t}
&=-\operatorname{Im}\bra{s}M_{a,\phi}\ket{d_a}
=-\operatorname{Im}\!\left[e^{i\phi g_s}\bra{b(t)}e^{-i\phi G}\ket{b(t)}\right] =-\bra{b(t)}\sin\!\left[\phi(g_s-G)\right]\ket{b(t)},
\qquad g_s=\frac N2.
\label{supeq-readout-exact-signal}
\end{align}

Differentiating at $\phi=0$ gives the response slope, while the matched echo restores the initial state and its local noise. With $\mu_b(t)=\bra{b(t)}G\ket{b(t)}$ and $\delta g(t)=N/2-\mu_b(t)$, we obtain
\begin{align}
\left.\partial_\phi\langle M_a\rangle_{\phi,t}\right|_0
&=-\delta g(t),\qquad \langle M_a\rangle_0=0,\qquad (\Delta M_a)_0^2=1.
\label{supeq-readout-noise}
\end{align}
For nonzero contrast, error propagation yields
\begin{equation}
(\Delta\phi)_0
=\frac{(\Delta M_a)_0}{|\partial_\phi\langle M_a\rangle_{\phi,t}|_0}
=\frac{1}{|\delta g(t)|},
\qquad F_M=[\delta g(t)]^2.
\label{supeq-readout-sensitivity}
\end{equation}
Here $F_M$ is the information extracted from the measured mean. An extensive contrast gives $(\Delta\phi)_0\propto N^{-1}$ at fixed $\nu$; the comparison with the QFI follows from Eq.~\eqref{supeq-readout-efficiency}.

\subsection{Sensitivity from the generator distribution}
\label{sec-readout-distribution}

\begin{figure}[!ht]
\centering
\includegraphics[width=0.55\linewidth]{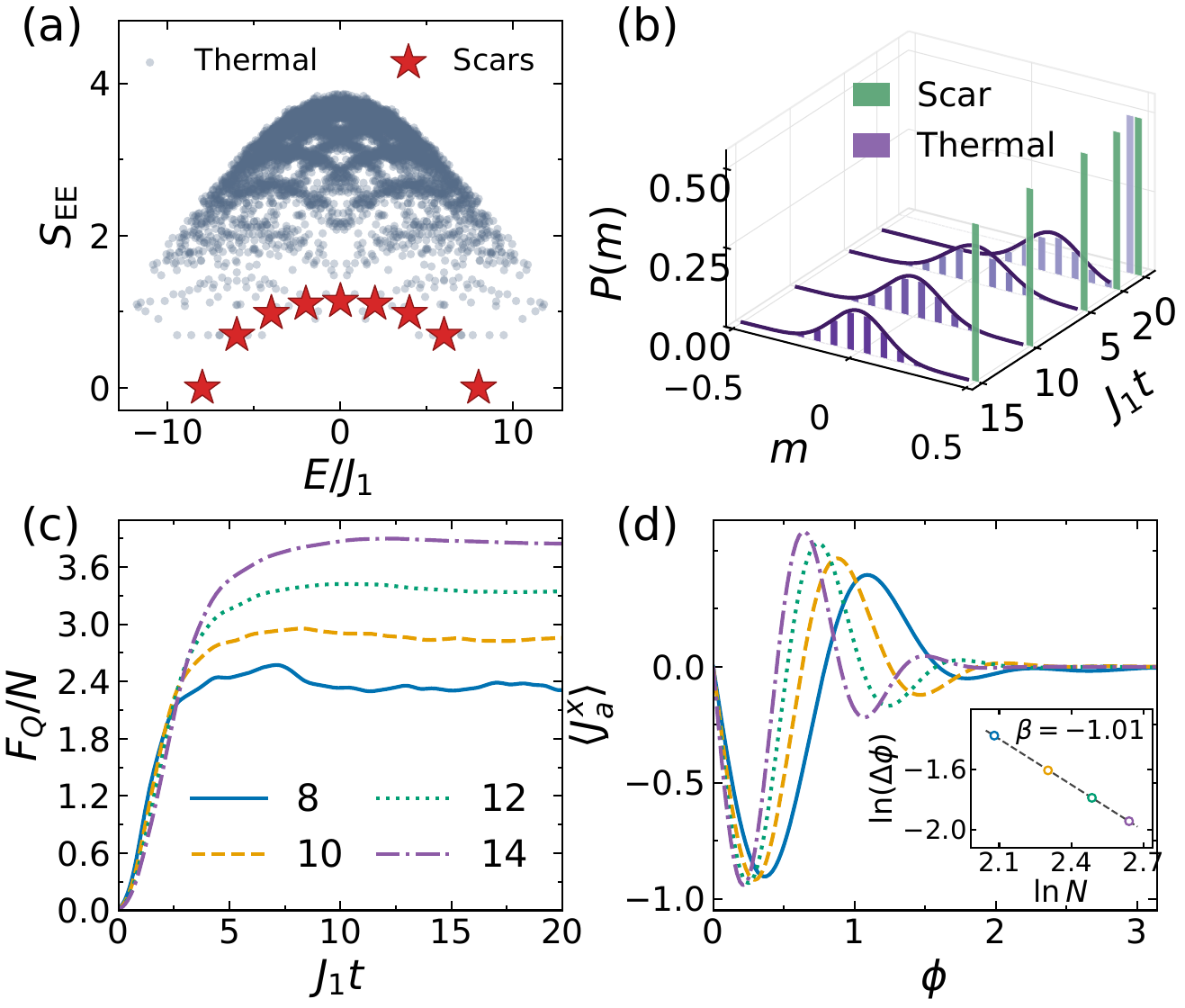}
\caption{Dynamical contrast-induced metrological gain and local readout in a spin-1 DMI chain.
(a) Half-chain entanglement entropy $S_{\rm EE}$ versus eigenenergy $E$ for $N=8$. The red stars identify the Dicke scars.
(b) Evolution of $P(m)$ for $N=14$ at $J_1t=0,2,5,10,15$, where $m$ is a measurement outcome of $S_x/N$, showing the stationary scar peak (green) and spreading complementary component (purple). Smooth curves are guides to the eye.
(c) Normalized QFI $F_Q/N=4\operatorname{Var}(S_x)/N$ for $N=8,10,12,14$.
(d) Local response $\langle J_a^x\rangle$ to encoding $e^{-i\phi S_x}$ with preparation and matched echo durations $J_1t=20$.
Inset: single-shot error-propagation sensitivity at $\phi=0$, with a finite-size fit $\delta\phi_0\propto N^{-1.01}$.
All panels use open boundaries and $J_2/J_1=0.6$;
$h_z/J_1=1$ in (a) and $h_z=0$ in (b)-(d).
Dynamics start from a central-site rotation $e^{i(\pi/4)J_a^x}\lvert s\rangle$ of the scar reference.}
\label{supfig1}
\end{figure}

Let $m$ denote an outcome of $G/N$, and let $\mathcal P_m$ project onto the eigenspace of $G$ with eigenvalue $Nm$. The probe distribution, denoted by $P(m)$ in Fig.~\ref{supfig1}(b), is
\begin{equation}
P_t(m)=\bra{\varphi(t)}\mathcal P_m\ket{\varphi(t)}
=\frac12\delta_{m,1/2}+\frac12P_{b,t}(m),
\qquad P_{b,t}(m)=\bra{b(t)}\mathcal P_m\ket{b(t)}.
\label{supeq-readout-generator-distribution}
\end{equation}
The branch cross terms vanish because $G\ket{s}=(N/2)\ket{s}$ and $\langle s|b(t)\rangle=0$, and $\sum_mP_t(m)=1$. Substitution into Eq.~\eqref{supeq-readout-exact-signal} gives
\begin{equation}
\langle J_a^x\rangle_{\phi,t}
=2\sum_mP_t(m)\sin\!\left[N\phi\left(m-\frac12\right)\right].
\label{supeq-readout-distribution-signal}
\end{equation}
Its zero-signal slope depends only on the first moment of $P_t(m)$:
\begin{equation}
\left.\partial_\phi\langle J_a^x\rangle_{\phi,t}\right|_0
=2N\sum_m\left(m-\frac12\right)P_t(m)
=2\langle G\rangle_{\varphi(t)}-N=-\delta g(t),
\label{supeq-readout-distribution-slope}
\end{equation}
where $\langle G\rangle_{\varphi(t)}=N\sum_m mP_t(m)=N/4+\mu_b(t)/2$. Combining this slope with the unit variance in Eq.~\eqref{supeq-readout-noise} yields
\begin{equation}
(\Delta\phi)_0
=\frac{1}{N\left|1-2\sum_m mP_t(m)\right|}
=\frac{1}{\left|N-2\langle G\rangle_{\varphi(t)}\right|}.
\label{supeq-readout-distribution-sensitivity}
\end{equation}
These relations apply to the balanced coherent probe with an ideal matched echo and nonzero slope; the sensitivity quoted here uses $\nu=1$.

\subsection{Numerical verification of dynamical contrast}

Fig.~\ref{supfig1} collects the spin-1 DMI spectrum, generator distribution, QFI and local readout for the protocol derived above. The open chain has nearest-neighbour coupling $J_1$ and next-nearest-neighbour coupling $J_2=0.6J_1$.
Dynamics retain the full $3^N$ Hilbert space, using a Chebyshev expansion with omitted Bessel-coefficient tail below $10^{-14}$ per interval~\cite{TalEzer1984Accurate, Dobrovitski2003Efficient}.
The spectrum uses exact diagonalization at $N=8$; QFI is sampled over $0\leq J_1t\leq20$ with spacing $0.1$.
The generator probabilities are obtained in the local eigenbasis $\{\ket{Q_x^-},\ket0,\ket{Q_x^+}\}$ with eigenvalues $-1/2,0,1/2$. The full discrete distribution enters Eq.~\eqref{supeq-readout-distribution-signal}; smooth curves in panel (b) are visual guides.
The size exponent in panel (d) is an unweighted fit of $\log(\Delta\phi)$ against $\log N$.

\FloatBarrier

\subsection{Locality and robustness of dynamical contrast}
\label{sec-robustness-locality}

\begin{figure}[!t]
\centering
\includegraphics[width=0.55\linewidth]{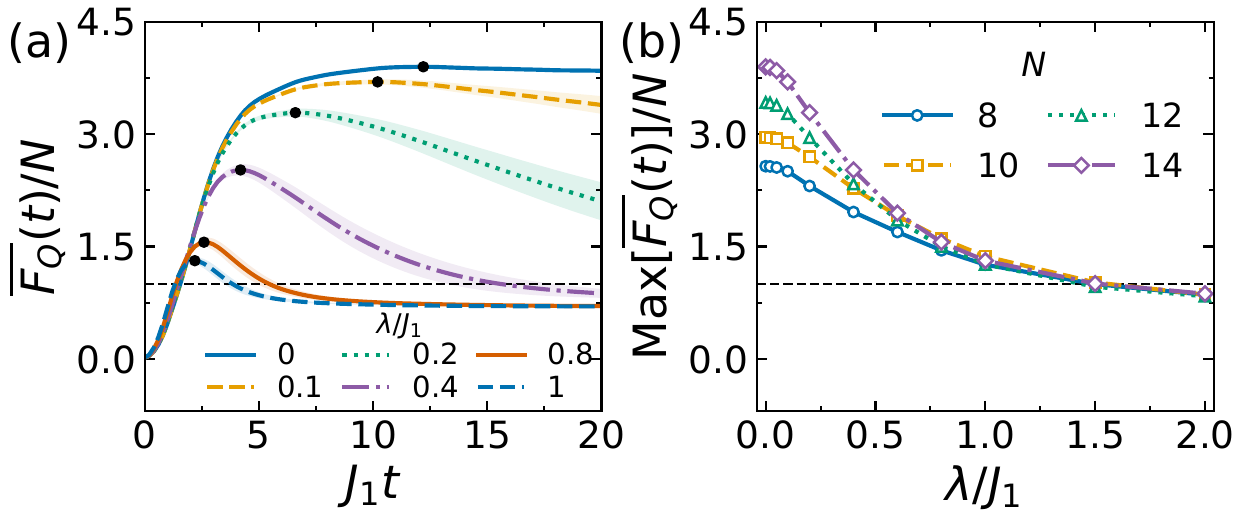}
\caption{Robustness of scar-referenced amplification against static random longitudinal fields.
(a) Disorder-averaged normalized QFI $\overline{F_Q}(t)/N$ for $N=14$ at different perturbation strengths.
For each realization, $F_Q=4\operatorname{Var}(S_x)$ is evaluated in the evolved pure state.
Shaded regions indicate one standard error of the mean, and black dots mark the maximum of each averaged curve.
(b) Maximum normalized QFI $\max [\overline{F_Q}(t)]/N$ versus $\lambda/J_1$ for $N=8,10,12,14$.
Maxima in both panels are evaluated on the sampled time grid $0\leq J_1t\leq20$, with spacing $J_1\Delta t=0.2$.
Black dashed lines indicate the separable-state bound $F_Q=N$.
Results are averaged over eight static disorder realizations.
All calculations use open boundaries, $J_2/J_1=0.6$, and $h_z=0$.}
\label{supfig2}
\end{figure}

We consider the longitudinal perturbation $H_\lambda=H_D+\lambda W$, with $W=\sum_j\epsilon_jJ_j^z/2$ and independent $\epsilon_j$ uniformly distributed over $[-1,1]$. Both components evolve under $U_\lambda(t)=e^{-iH_\lambda t}$: $\ket{s_\lambda(t)}=U_\lambda(t)\ket{s}$ and $\ket{b_\lambda(t)}=U_\lambda(t)\ket{d_a}$. Define their generator means $\mu_\alpha(t)=\bra{\alpha_\lambda(t)}G\ket{\alpha_\lambda(t)}$, variances $\sigma_\alpha^2(t)=\operatorname{Var}_{\alpha_\lambda(t)}(G)$, and contrast $\delta g_\lambda(t)=\mu_s(t)-\mu_b(t)$, where $\alpha=s,b$.
For bounded finite-range interactions on a $d$-dimensional lattice of unit spacing, the initially local difference is constrained by the Lieb--Robinson bound~\cite{Lieb1972The}:
\begin{equation}
|\delta g_\lambda(t)|\leq
\min\!\left\{N,C_d[1+v_{\rm LR}t]^d\right\},
\label{supeq-robust-contrast-bound}
\end{equation}
where $C_d$ is independent of $N$. Extensive contrast therefore requires at least a propagation time of order $N^{1/d}/v_{\rm LR}$. To estimate its actual growth in the weak-perturbation regime, we assume a ballistic front with velocity $v_{\rm f}\leq v_{\rm LR}$ and rapid relaxation to zero polarization behind it. The number of relaxed sites is then approximated by
\begin{equation}
\mathcal V_d(t)\simeq\min\!\left\{N,1+c_d(v_{\rm f}t)^d\right\},
\label{supeq-robust-effective-volume}
\end{equation}
with a geometric factor $c_d$. This ballistic estimate is an additional dynamical assumption and applies beyond the microscopic transient.

Weak coupling between the scar manifold and an effectively continuous thermal spectrum yields Fermi-golden-rule scattering rates~\cite{MondragonShem2021Fate}. When scattering controls polarization relaxation, we use $r_s(t)\simeq e^{-\Gamma_s t}$ with an effective rate $\Gamma_s\propto\lambda^2$. Outside the seed's propagation front, both components share approximately the same decaying background. Thus
\begin{equation}
\mu_s(t)\simeq\frac N2r_s(t),\qquad
\mu_b(t)\simeq\frac{N-\mathcal V_d(t)}2r_s(t),\qquad
\delta g_\lambda(t)\simeq\frac{\mathcal V_d(t)}2e^{-\Gamma_s t}.
\label{supeq-robust-front-contrast}
\end{equation}
This kinetic ansatz captures perturbation-induced loss of contrast through polarization decay. The effective $\Gamma_s$ need not equal the many-body escape rate, and it does not describe loss of coherence between the components under their common unitary evolution.

For this longitudinal disorder, $H_\lambda$ and $G$ preserve the opposite parities of $\ket{s_\lambda}$ and $\ket{b_\lambda}$ under $\Pi=(-1)^{\hat N_0}$. Their cross matrix elements of $G$ and $G^2$ therefore vanish. For each disorder realization, the balanced coherent probe has
\begin{equation}
F_Q(t;\lambda)=2\sigma_s^2(t)+2\sigma_b^2(t)+[\delta g_\lambda(t)]^2,
\qquad
F_Q^{\rm contrast}(t;\lambda)\equiv[\delta g_\lambda(t)]^2
\simeq\frac14\mathcal V_d^2(t)e^{-2\Gamma_s t}.
\label{supeq-robust-qfi-exact}
\end{equation}
In the amplified regime $c_d(v_{\rm f}t)^d\gg1$, the contrast contribution grows as $t^{2d}$ while $\Gamma_s t\ll1$. Before volume saturation, its logarithmic growth rate is
\begin{equation}
\frac{d}{dt}\ln F_Q^{\rm contrast}
\simeq2\left[\frac{\dot{\mathcal V}_d(t)}{\mathcal V_d(t)}-\Gamma_s\right]
\simeq2\left(\frac d t-\Gamma_s\right).
\label{supeq-robust-optimal-condition}
\end{equation}
After saturation, this contribution decays as $e^{-2\Gamma_s t}$. For $\Gamma_s>0$, this model therefore gives a finite-time maximum of the contrast contribution. When the peak lies in the amplified regime, it occurs at approximately
\begin{equation}
t_{\rm opt}\simeq\min\!\left\{\tau_{\rm amp},\frac d{\Gamma_s}\right\},
\qquad
\tau_{\rm amp}\simeq\frac{(N/c_d)^{1/d}}{v_{\rm f}},
\qquad
F_{Q,\rm max}^{\rm contrast}\simeq
\frac14\mathcal V_d^2(t_{\rm opt})e^{-2\Gamma_s t_{\rm opt}}.
\label{supeq-robust-optimal-contrast}
\end{equation}
In particular, $\Gamma_s\tau_{\rm amp}\ll1$ gives $F_{Q,\rm max}^{\rm contrast}\simeq N^2/4$, defining a finite-size window for nearly ideal enhancement. These estimates locate the total QFI peak when the branch-variance terms are subleading.

Fig.~\ref{supfig2} tests the preparation-stage QFI under the static random fields defined above. Each curve averages eight disorder realizations over $0\leq J_1t\leq20$ with spacing $0.2$; shaded bands are standard errors, and maxima are taken after disorder averaging. The weak-disorder results retain substantial probe-state enhancement.

\FloatBarrier

\section{Experimental implementations}
\label{sec-experimental-implementations}

\subsection{NV-center ensemble implementation}
\label{sec-nv-sensing}

Two spectrally resolved orientation groups of NV centers, $A$ and $B$, provide a spin-1 platform for microwave Hamiltonian engineering~\cite{Zhou2024Robust}. We consider the ideal bipartite XY model with $N_A=N_B=N/2$,
\begin{equation}
H_{\rm XY}^{(0)}=\sum_{i\in A,j\in B}\mathcal J_{ij}
\left(S_i^xS_j^x+S_i^yS_j^y\right),
\qquad \mathcal J_{ij}=D_{ij}/6,
\label{supeq-nv-target}
\end{equation}
where $S_i^\alpha$ are physical spin-1 operators in the local NV bases. Group-selective control retains the AB couplings in the average Hamiltonian. Their dipolar coefficients are
\begin{equation}
D_{ij}=\frac{C_{\rm dd}}{r_{ij}^3}
\left[\mathbf n_A\cdot\mathbf n_B
-3(\mathbf n_A\cdot\hat{\mathbf r}_{ij})(\mathbf n_B\cdot\hat{\mathbf r}_{ij})\right],
\label{supeq-nv-dipoles}
\end{equation}
with $\mathbf n_A=(1,1,1)/\sqrt3$, $\mathbf n_B=(1,-1,-1)/\sqrt3$, $\mathbf r_{ij}=r_{ij}\hat{\mathbf r}_{ij}$, and $C_{\rm dd}\simeq2\pi\times52\,\mathrm{MHz}\,\mathrm{nm}^3$. All AB couplings retain their geometric signs and magnitudes. The calculations use the ideal average Hamiltonian, without on-site fields or finite-pulse and finite-cycle corrections.

Writing $\ket{q_\pm}=(\ket{+1}\pm\ket{-1})/\sqrt2$, the product reference is
\begin{equation}
\ket{s}=\bigotimes_{i\in A}\ket{q_+}_i
\bigotimes_{j\in B}\ket{q_-}_j,
\qquad H_{\rm XY}^{(0)}\ket{s}=0.
\label{supeq-nv-reference}
\end{equation}
Each AB bond annihilates this state because the contributions from $\ket{+1,-1}$ and $\ket{-1,+1}$ cancel. A global physical-spin rotation prepares the probe input,
\begin{align}
\ket{\psi_0}
&=e^{i\theta\sum_iS_i^x}\ket{s}
=\bigotimes_{i\in A}\left(\cos\theta\ket{q_+}_i+i\sin\theta\ket0_i\right)
\bigotimes_{j\in B}\ket{q_-}_j,\nonumber\\
w_s&=|\langle s|\psi_0\rangle|^2=\cos^{2N_A}\theta=\frac12,
\qquad \theta=\arccos\!\left(2^{-1/(2N_A)}\right).
\label{supeq-nv-seed}
\end{align}
Group $B$ is unchanged because $S^x\ket{q_-}=0$. The input remains separable and contains the multiple-defect configurations generated by rotating all sites in $A$; the size-dependent angle fixes the reference weight at $1/2$.

The state evolves as $\ket{\psi(t)}=e^{-iH_{\rm XY}^{(0)}t}\ket{\psi_0}$. For phase encoding $e^{-i\phi G_{\rm NV}}$, take $a_i=+1$ on $A$ and $a_i=-1$ on $B$ and define
\begin{equation}
G_{\rm NV}=\sum_i a_i s_i^x,
\qquad s_i^x=\frac{\ket{+1}_i\bra{-1}+\ket{-1}_i\bra{+1}}2,
\qquad F_Q(t)=4\operatorname{Var}_{\psi(t)}(G_{\rm NV}).
\label{supeq-nv-qfi}
\end{equation}
The embedded operator $s_i^x$ is distinct from the physical $S_i^x$ used for preparation and gives the separable-state bound $F_Q\leq N$. Since $G_{\rm NV}\ket{s}=(N/2)\ket{s}$, the unseeded reference has zero QFI, while the globally seeded probe can develop the contrast contribution described in Eq.~\eqref{supeq-branch-qfi}.

\begin{figure}[!t]
\centering
\includegraphics[width=0.65\linewidth]{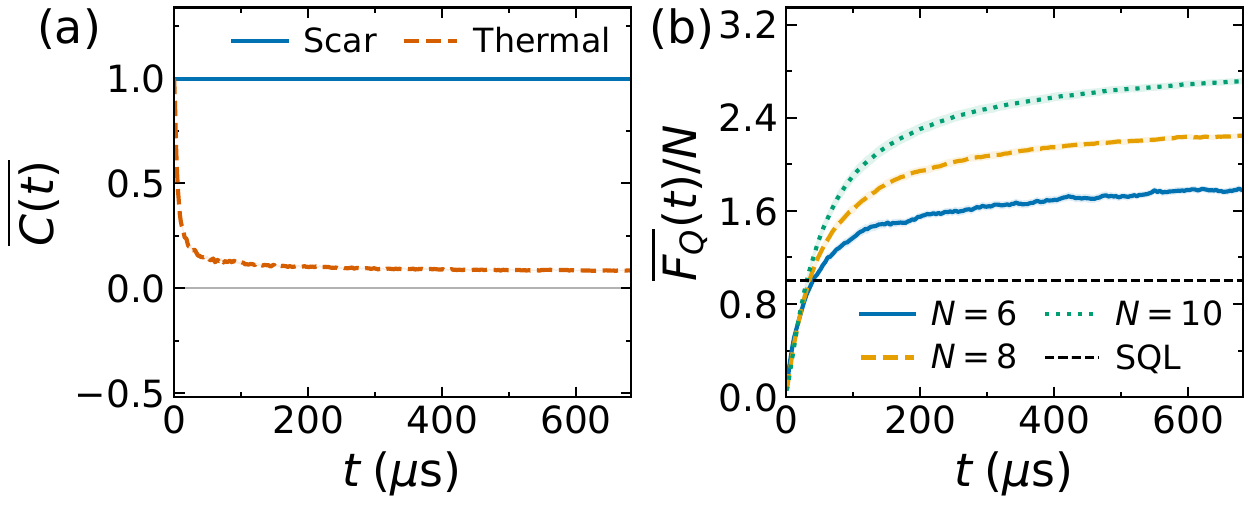}
\caption{\textbf{Scar memory and QFI generation in the ideal NV model.}
(a) Local memory for $N=10$, starting from the scar (blue) or the independent all-zero comparison state (orange).
(b) Mean pure-state QFI per spin for globally seeded probes with $N=6,8,10$ (blue, orange, green), with $w_s=1/2$. The dashed line is the separable-state bound.
Each curve averages $100$ independent geometries, sampled uniformly in an open three-dimensional cube at a nominal $4$ ppm per orientation group with a $5\,\mathrm{nm}$ minimum separation. Shading and quoted uncertainties are pointwise standard errors across geometries. The simulated interval is $0\leq t\leq682.1\,\mu\mathrm{s}$.}
\label{supfig-nv-qfi}
\end{figure}

We evolve the ideal model with a Chebyshev expansion~\cite{TalEzer1984Accurate}. Fig.~\ref{supfig-nv-qfi}(a) compares the reference with the independently evolved product input $\ket0^{\otimes N}$ using the local return memory
\begin{equation}
C_\chi(t)=\frac{3p_\chi(t)-1}{2},
\qquad p_\chi(t)=\frac1N\sum_i\bra{\chi_i}\rho_i^{(\chi)}(t)\ket{\chi_i},
\label{supeq-nv-memory}
\end{equation}
where $\rho_i^{(\chi)}$ is the reduced state at site $i$ for the input $\ket\chi=\bigotimes_i\ket{\chi_i}$. The scar retains $C_s=1$, whereas the all-zero comparison loses most of its initial local memory.

Fig.~\ref{supfig-nv-qfi}(b) shows that the globally rotated probes develop QFI above the separable-state bound. For $N=6,8,10$, the largest sampled mean values of $F_Q/N$ are $1.790\pm0.030$, $2.246\pm0.022$, and $2.717\pm0.027$, respectively. The $N=10$ maximum occurs at the end of the simulated window. These results establish finite-size resource generation in the ideal model; extracting the gain with a specified readout remains to be demonstrated.

\FloatBarrier

\subsection{Digital implementation}
\label{sec-digital-implementation}

CZ gates and local rotations implement the facilitated spin flips of the Rydberg model. In the logical basis $\{\ket0,\ket1\}$, define $n_j=\ket1_j\bra1$, $X_j=\ket0_j\bra1+\ket1_j\bra0$, and $Z_j=2n_j-1$. We use the open-chain Hamiltonian
\begin{equation}
H_{\rm dig}=J\sum_{j=2}^{N}Q_jX_j,
\qquad
Q_j=1-(1-n_{j-1})(1-n_{j+1}),
\qquad n_{N+1}=0.
\label{supeq-digital-model}
\end{equation}
Here $Q_j=P_j+P_j^{\prime}$ permits a flip when at least one neighbor is excited. Site $1$ is the seed and is never driven during amplification. The vacuum $\ket{s}=\ket0^{\otimes N}$ is stationary, whereas $\ket{d_1}=X_1\ket{s}$ initiates excitation spreading.

\begin{figure}[!t]
\centering
\includegraphics[width=0.99\linewidth]{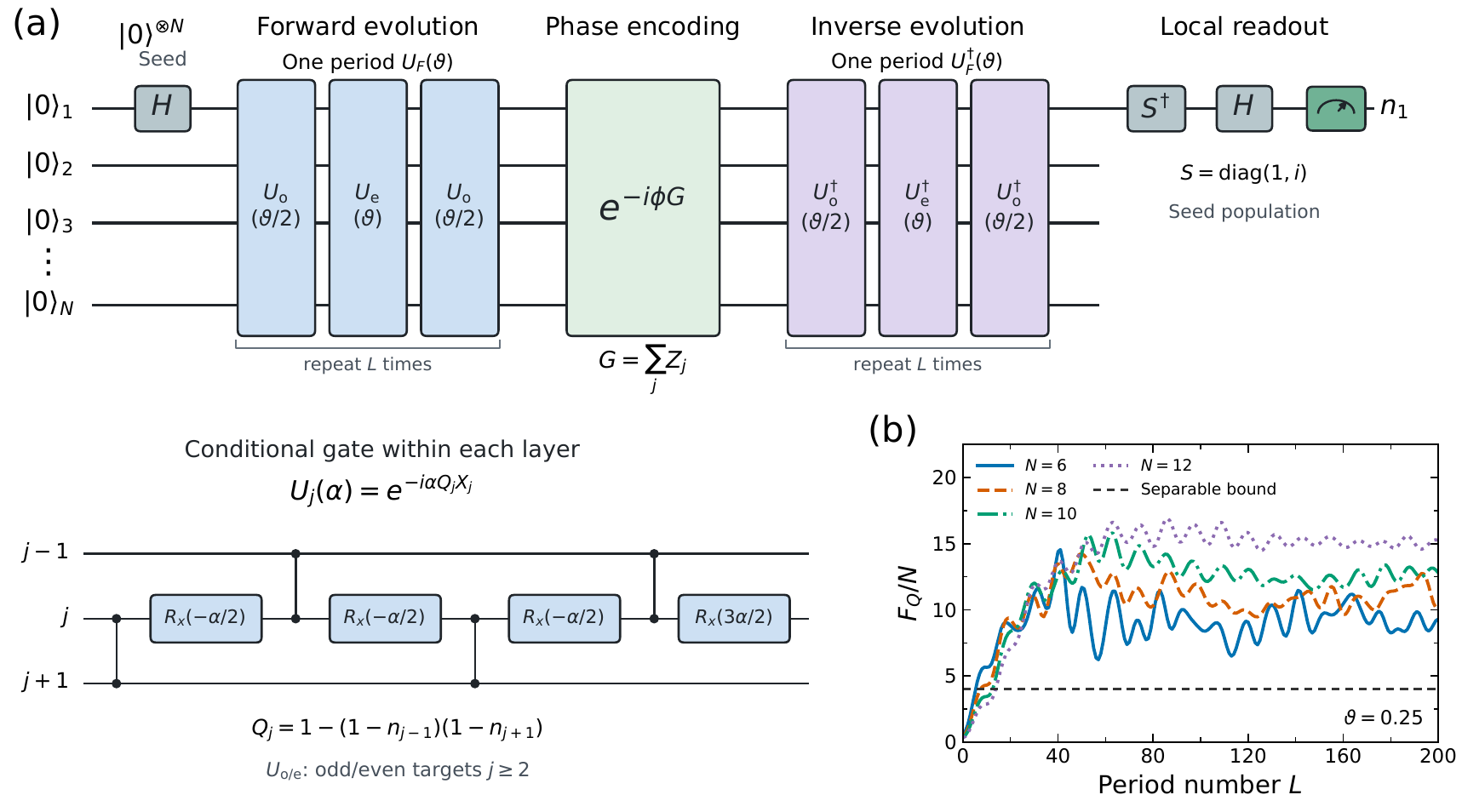}
\caption{\textbf{Digital implementation and generation of metrological entanglement.}
(a) Protocol starting from $\ket{s}=\ket0^{\otimes N}$. A Hadamard gate $H$ on site $1$ prepares $(\ket{s}+\ket{d_1})/\sqrt2$, with $\ket{d_1}=X_1\ket{s}$.
One symmetric period $U_F(\vartheta)=U_{\rm o}(\vartheta/2)U_{\rm e}(\vartheta)U_{\rm o}(\vartheta/2)$ is shown in each direction and repeated $L$ times.
Global encoding uses $G=\sum_jZ_j=2K-N$; after the matched inverse, $S^\dagger$ followed by $H$ maps the phase-sensitive signal onto the seed population $n_1$, where $S=\operatorname{diag}(1,i)$.
The lower-left part of (a) shows the exact decomposition of an interior conditional gate $U_j(\alpha)$ into four CZ gates (connected filled dots) and four local $R_x$ rotations, applied from left to right.
The odd and even layers act on targets $j\geq2$; the seed is never a rotation target during amplification.
(b) Pure-state QFI per spin for $N=6,8,10,12$ over $L=0,\ldots,200$ periods at $\vartheta=J\delta t=0.25$.
The dashed horizontal line marks the SQL, $F_Q/N=4$, for the stated Pauli-generator convention.
Each point is calculated by applying the ideal CZ and rotation gates to the full state vector; gate noise is not included.}
\label{supfig-digital-circuit-qfi}
\end{figure}

With $R_x^{(j)}(\alpha)=e^{-i\alpha X_j/2}$ and $\mathrm{CZ}=\operatorname{diag}(1,1,1,-1)$, an interior conditional gate has the exact decomposition illustrated in the lower-left part of Fig.~\ref{supfig-digital-circuit-qfi}(a),
\begin{align}
U_j(\vartheta)&=e^{-i\vartheta Q_jX_j}=R_x^{(j)}(3\vartheta/2)\,\mathrm{CZ}_{j-1,j}\,
R_x^{(j)}(-\vartheta/2)\,\mathrm{CZ}_{j+1,j} R_x^{(j)}(-\vartheta/2)\,\mathrm{CZ}_{j-1,j}\,
R_x^{(j)}(-\vartheta/2)\,\mathrm{CZ}_{j+1,j}.
\label{supeq-digital-conditional-gate}
\end{align}
Products act from right to left, and $\vartheta=J\delta t$. The four CZ gates and four local rotations apply $R_x^{(j)}(2\vartheta)$ when either neighbor is excited and the identity otherwise. At the right boundary,
\begin{equation}
U_N(\vartheta)=e^{-i\vartheta n_{N-1}X_N}
=R_x^{(N)}(\vartheta)\,\mathrm{CZ}_{N-1,N}\,
R_x^{(N)}(-\vartheta)\,\mathrm{CZ}_{N-1,N}.
\label{supeq-digital-boundary-gate}
\end{equation}
Gates with the same target parity commute. Defining $U_{\rm o,e}(\alpha)=\prod_{j\in\mathrm{odd,even};\,j\geq2}U_j(\alpha)$, the symmetric circuit
\begin{equation}
U_F(\vartheta)=U_{\rm o}(\vartheta/2)U_{\rm e}(\vartheta)U_{\rm o}(\vartheta/2),
\qquad U=[U_F(\vartheta)]^L.
\label{supeq-digital-step}
\end{equation}
approximates $e^{-iH_{\rm dig}t}$ to second order in $\delta t$ at $t=L\delta t$. For any step angle, $U\ket{s}=\ket{s}$ and $[U,Z_1]=0$ hold exactly. Since $\mathrm{CZ}^\dagger=\mathrm{CZ}$ and $R_x^\dagger(\alpha)=R_x(-\alpha)$, the matched inverse is implemented by reversing the pulse order and negating all rotation angles, with the same number of CZ gates.

Fig.~\ref{supfig-digital-circuit-qfi}(a) shows the sensing sequence. Starting from $\ket{s}$, a Hadamard gate on site $1$ prepares $(\ket{s}+\ket{d_1})/\sqrt2$, and $U$ produces $\ket{\varphi}=(\ket{s}+\ket b)/\sqrt2$, with $\ket b=U\ket{d_1}$. With preparation gates off, we encode $e^{-i\phi G}$, where $G=\sum_jZ_j=2K-N$ and $K=\sum_jn_j$, then apply $U^\dagger$.
A local $S^\dagger$ gate followed by a Hadamard gate converts the phase-sensitive quadrature into the measured seed population $n_1$, with $S=\operatorname{diag}(1,i)$.
Define $P_b(k)=\bra b\Pi_k\ket b$, with $\Pi_k$ projecting onto $K=k$, and let $\bar k$ and $v_k$ be its mean and variance. The conserved seed sectors give the detection probability $p_1(\phi)=\Pr(n_1=1\mid\phi)$ and zero-phase information
\begin{align}
p_1(\phi)&=\frac12\left[1+\sum_{k=0}^{N}P_b(k)\sin(2k\phi)\right],\label{supeq-digital-signal}\\
F_Q&=4(\bar k^2+2v_k),\qquad F_{n_1}(0)=4\bar k^2,
\qquad \delta\phi=\frac{1}{2\bar k}.
\label{supeq-digital-information}
\end{align}
At $\phi=0$, $p_1=1/2$ and $\partial_\phi p_1=\bar k$, giving the stated binary-outcome Fisher information. The Hadamard preparation changes the initial branch phase relative to Sec.~\ref{sec-general-protocol-derivation}, leaving the QFI unchanged; the analysis gates select the corresponding readout quadrature. Excitation spreading builds $\delta g=-2\bar k$, and $\bar k\propto N$ would yield $F_{n_1}\propto N^2$.

Fig.~\ref{supfig-digital-circuit-qfi}(b) evaluates $F_Q=4\operatorname{Var}(G_{\rm dig})$ by applying every CZ and rotation gate to the full state vector, for $N=6,8,10,12$, $\vartheta=0.25$, and $L=0,\ldots,200$.
The initially separable probe has $F_Q=4$; excitation spreading raises $F_Q/N$ above the SQL value $4$ for all four sizes.
At $L=200$, $F_Q/N=9.29,10.18,12.81,15.26$, respectively, showing that metrologically useful entanglement persists to the end of the simulated interval despite finite-size oscillations.

\FloatBarrier

\bibliography{ref}